\documentclass[a4paper,11pt]{article}
\pdfoutput=1 

\usepackage{jheppub} 

\usepackage[T1]{fontenc} 
\usepackage{braket}
\usepackage[dvipsnames]{xcolor}
\usepackage{graphicx}

\usepackage{slashed}
\usepackage{amsmath, amssymb}
\usepackage{bbold}
\usepackage{makecell}
\usepackage{comment}

\usepackage{tikz}
\usepackage{pgfplots}           
\pgfplotsset{compat=1.17}       
\usetikzlibrary{arrows.meta}    

\title{\boldmath Spectral origin of nearly gapless modes in BTZ. Part I: Schwarzian bound states and the Levinson transition}

\author{Robinson Mancilla \\}

\affiliation{Physique Théorique et Mathématique and International Solvay Institutes,\\
Université Libre de Bruxelles (ULB), Campus Plaine C.P. 231, Boulevard du Triomphe, 1050 Brussels, Belgium.}
\emailAdd{robinson.mancilla.perez@ulb.be}

\abstract{
We investigate the spectral origin of nearly gapless
gravitational modes in BTZ to understand the validity of
perturbation theory in the extremal throat. Rather than
starting from the zero modes of the throat, we follow
the scattering poles of the exact finite-temperature
radial problem. By continuing the radial operator from
the real to the complex Euclidean section while retaining
its original Hilbert space, we establish that both the
Schwarzian and rotational poles originate as scattering
resonances. The Schwarzian poles undergo a Levinson
transition from resonances to bound states for
$2\leq |k|<T_R/T$, whereas the rotational poles remain
scattering resonances even in the extremal limit.
The resulting Schwarzian bound states provide the spectral
basis for conventional eigenvalue perturbation theory at
low temperatures. We explicitly decompose the gravitational
one-loop determinant into continuous and discrete contributions
and show that the $\frac32\log T$ term in
$\log Z_{\rm 1-loop}$ originates not from the Levinson
transition itself, but from the accumulation of axisymmetric
Schwarzian bound-state poles near a logarithmic branch point.
This spectral distinction explains the contrasting validity
of near-horizon perturbation theory in the two sectors.
}

\begin{document} 
\maketitle
\flushbottom

\section{Introduction}
\label{sec:intro}

An important development in our understanding of near-extremal
black holes has been the observation that quantum fluctuations
around these geometries can give rise to large corrections to
their low-temperature thermodynamics. A successful approach
to capturing these corrections is to study the Euclidean path
integral around the near-horizon geometry of extremal black
holes and treat the effects of temperature perturbatively.
The zero modes of the extremal throat acquire nonzero
eigenvalues upon turning on the temperature, providing an
effective description of the near-extremal regime in terms
of nearly gapless modes. A particularly well-studied example
is the Schwarzian sector, whose contribution to the partition
function gives rise to a characteristic $T^{3/2}$ prefactor
and, consequently, to a logarithmic correction to the black
hole entropy
\cite{Iliesiu:2020qvm,Heydeman:2020hhw,Iliesiu:2022onk,Banerjee:2023quv};
see \cite{Turiaci:2023wrh} for a review.

This approach has motivated the investigation of quantum
fluctuations near extremality in a variety of settings,
including rotating black holes in four dimensions
\cite{Kapec:2023ruw,Rakic:2023vhv,Maulik:2024dwq,Arnaudo:2024bbd,Arnaudo:2025btb},
de Sitter black holes
\cite{Blacker:2025zca,Maulik:2025phe,Arnaudo:2025btb},
black holes in three-dimensional gravity
\cite{Ghosh:2019rcj,Kapec:2024zdj,Acito:2025hka,Bac:2026eqj},
black holes in supergravity
\cite{Banerjee:2023gll,Heydeman:2024ezi,Heydeman:2024fgk},
and higher-derivative black holes
\cite{Despontin:2026xzg,Acito:2026mmf,Bueno:2026bby,Anand:2026txr,Alvarado:2026kio}.

A complementary approach to the one described above is to
stay away from the horizon and study the quantum fluctuations
around the full black hole geometry at finite temperature,
taking the extremal limit only at the end of the calculation.
The BTZ black hole provides a particularly useful example in
this regard. Its one-loop partition function is known exactly
\cite{Maloney:2007ud,Giombi:2008vd} and can be reconstructed
from the quasinormal spectrum through the formula of Denef,
Hartnoll and Sachdev (DHS)
\cite{Denef:2009kn,Datta:2011za,Castro:2017mfj}.
Using this representation, \cite{Kapec:2024zdj} identified
the branch of undamped graviton quasinormal modes responsible
for the $T^{3/2}$ prefactor, highlighting the importance of
the exclusion of the Matsubara modes with $|k|\leq1$.
This approach was subsequently extended to rotating black
holes in four dimensions by expressing the one-loop
determinant in terms of the connection coefficients of the
Heun equation \cite{Arnaudo:2024bbd,Arnaudo:2025btb}.

While the analysis of fluctuations in the full geometry
allows us to account directly for the coupling between the
near-horizon and asymptotic regions, it requires control over
the spectral problem of the full black hole geometry.
An advantage of the near-horizon approach is that it
circumvents this difficulty: it allows us to extract the
leading quantum corrections from a region that is only part
of the full geometry\footnote{Recent studies have identified
general conditions under which the perturbative lifting of
the near-horizon tensor zero modes reproduces the
characteristic Schwarzian temperature dependence
\cite{PandoZayas:2026vbg,Cheng:2026urz}.}. The agreement between the two
approaches is therefore a remarkable feature of these
calculations. It is natural to ask under what circumstances
the perturbative lifting of the zero modes of the extremal
throat captures the low-temperature quantum fluctuations
of the full black hole geometry.

That the agreement between the two approaches is not
guaranteed has become particularly clear in recent studies
of near-extremal black holes in AdS$_3$. In addition to
the Schwarzian zero modes, the extremal BTZ throat admits
another family of normalizable zero modes associated with
the $U(1)$ rotational isometry. Despite satisfying the
same normalizability requirements at zero temperature,
the two families respond very differently to the
finite-temperature deformation. While perturbation theory
in the throat reproduces the eigenvalue correction of
the Schwarzian modes, it fails to do so for the rotational
modes, for which the first-order correction to the
eigenfunction is not normalizable in the throat
\cite{Bac:2026eqj,Despontin:2026xzg}; see also
\cite{Kolanowski:2024zrq,Banerjee:2026pad} for a related discussion.
A similar difficulty was identified in \cite{Bac:2026eqj}
for the Chern--Simons gauge fields of AdS$_3$ supergravity.
In this case, the perturbative deformation of the throat
does not lift the gauge zero modes, whereas the analysis
of fluctuations in the full BTZ geometry reveals a
nontrivial contribution from this sector to the
low-temperature partition function.

In \cite{Bac:2026eqj}, the origin of this discrepancy was
identified by examining the non-normalizable corrections
to the eigenfunctions obtained from the full BTZ geometry. In \cite{Despontin:2026xzg}, we showed that the discrepancy
between the eigenvalue corrections of the rotational modes
in the throat and in the full geometry can be resolved
by allowing for non-normalizable corrections to the
eigenfunctions. This amounts to enlarging the space of
fluctuations entering perturbation theory and taking into
account the nonvanishing boundary flux associated with
these corrections. It is then natural to ask what
distinguishes the zero modes for which conventional
perturbation theory in the throat is reliable from those
for which it fails, and whether a more systematic
understanding of this distinction can provide a prescription
for recovering the physics missed by the near-horizon
calculation.

To address these questions, we find it useful to reverse
the logic of the near-horizon approach. Rather than starting
with the zero modes of the extremal throat and studying
their response to a temperature deformation, we would like
to identify the corresponding fluctuations directly in
the full geometry at finite temperature and understand
how they become nearly gapless as extremality is approached.
In particular, their nearly gapless character is a property
of the low-temperature regime and does not, by itself,
establish their spectral interpretation at finite temperature.

The BTZ black hole provides a natural setting in which
to address this question, although at first sight the
existing descriptions do not seem to agree. In
\cite{Kapec:2024zdj}, the BTZ one-loop partition function is
reconstructed entirely from the continuous spectrum of
the gravitational kinetic operators. On the other hand,
a direct analysis of metric fluctuations around the full
BTZ geometry reveals a tower of normalizable eigenmodes
that reduce to the Schwarzian zero modes in the extremal
throat
\cite{Kolanowski:2024zrq,Acito:2025hka,Bac:2026eqj,Despontin:2026xzg}.
It is then natural to ask how these two apparently
different spectral descriptions can reproduce the same
low-temperature behavior.

An intriguing feature of the latter construction was identified
in \cite{Kolanowski:2024zrq}: at finite temperature, the
normalizability condition restricts the Schwarzian tower to
a finite number of Matsubara modes. This observation was
subsequently emphasized in \cite{Castro:2025itb} as a feature
of the full-geometry approach that deserves further understanding.
Normalizability alone, however, does not guarantee that the
metric fluctuations remain subleading with respect to the
background metric. Their asymptotic behavior depends on both
the temperature and the Matsubara number, and for sufficiently
large Matsubara numbers these fluctuations can become dominant
with respect to the background. Requiring them to remain
subleading therefore imposes a further, physically motivated,
temperature-dependent restriction on the tower
\cite{Acito:2025hka,Bac:2026eqj,Despontin:2026xzg}.
What is the spectral origin of the finite Schwarzian tower,
and how is it related to these different restrictions?

Our aim here is to address these questions from the perspective
of scattering theory. The starting point of our analysis is
the spectral measure associated with the radial problem of
gravitational fluctuations around Euclidean BTZ. As established
by the Krein--Friedel--Lloyd formula, the modification of the
continuum density of states with respect to a reference system
is encoded in the logarithmic derivative of the scattering
matrix \cite{Krein:1953,Friedel:1952,Lloyd:1967,Guo:2022row}.
The meromorphic continuation of the scattering matrix
therefore allows us to study the continuum contribution
to the one-loop partition function in terms of its poles
and zeros. What will be particularly important for our
analysis is that the location of the scattering poles also
contains information about the discrete spectrum of the
operator \cite{Dyatlov:2019,zworski2017}. In this way, the
scattering problem provides a common framework for studying
both the continuous and discrete contributions to the
partition function.

We first illustrate the underlying mechanism in a simple
quantum-mechanical model: a free particle on the half-line
with Robin boundary conditions. This model allows us to
distinguish two phenomena: the transition from a scattering
resonance to a normalizable bound state, accompanied by
a redistribution of spectral weight between the continuous
and discrete spectra, as described by Levinson's theorem
\cite{Levinson:1949,Poliatzky:1992gn}; and the approach of
a scattering pole to a zero of the kinetic spectral
function. We also consider a complex Robin parameter,
for which the operator is no longer self-adjoint, in
preparation for our analysis of near-extremal BTZ on a
complex Euclidean section
\cite{Kontsevich:2021dmb,Witten:2021nzp}.

Starting from the spectral measure for spinning fields on
Euclidean BTZ derived in \cite{Kapec:2024zdj}, we identify
two families of poles of the scattering matrix associated
with the polarization factor of the graviton. By constructing
the corresponding tensor profiles, we establish their relation
to the Schwarzian and rotational modes found in previous
analyses of gravitational fluctuations around BTZ
\cite{Acito:2025hka,Bac:2026eqj,Despontin:2026xzg}. In particular, both
families contain an axisymmetric tower of poles that approach
zeros of the kinetic spectral function in the extremal limit.

To establish the spectral interpretation of these poles,
we must specify the Hilbert space in which the radial
eigenvalue problem is formulated. On the real Euclidean
section, the scattering problem naturally provides a
Hermitian norm for tensor fluctuations. As in our
quantum-mechanical model, we continue the radial operator
to the complex Euclidean section while retaining its
original radial Hilbert space. It is with respect to
this norm that we distinguish normalizable bound states
from scattering resonances.

On the real Euclidean section, both polarization families
remain scattering resonances. On the complex Euclidean
section, however, the Schwarzian poles cross the real
axis as the temperature is lowered. By examining the
corresponding tensor profiles, we establish that they
are square-integrable with respect to the radial norm
precisely when
\begin{equation}
    2\leq |k|<\frac{T_R}{T}~,
\end{equation}
where $k$ is the Matsubara number, $T$ is the black hole
temperature, and $T_R$ is the right-moving temperature.
The existence of a finite, temperature-dependent Schwarzian
tower is therefore not a drawback of the full-geometry
construction, but a direct manifestation of the Levinson
transition. Moreover, this condition is stronger than the
requirement $|k|<2T_R/T$ obtained by demanding that the
metric fluctuations remain subleading with respect to the
background. The rotational poles, in contrast, remain
scattering resonances throughout the physical temperature
range.

We then examine how the Levinson transition manifests itself
in the gravitational one-loop partition function. Analytically
continuing (AC) the determinant from the real to the complex
Euclidean section is not equivalent to evaluating the
continuum contribution directly on the complex section.
The two are related by the contribution of the emerging
bound states,
\begin{equation}
    \operatorname{AC}\!\left[Z_{\rm cont}^{\rm real}\right]
    =
    Z_{\rm cont}^{\rm complex}\,
    Z_{\rm b.s.}^{\rm complex}~.
\end{equation}
This relation, which we refer to as the Levinson theorem
at one loop, reconciles the continuous-spectrum description
of \cite{Kapec:2024zdj} with the bound states observed in
\cite{Kolanowski:2024zrq,Acito:2025hka,Bac:2026eqj,Despontin:2026xzg}.

The spectral decomposition of the determinant also allows us
to identify the origin of the logarithmic correction.
The rotational poles remain scattering resonances, and their
continuum contribution cancels exactly against the ghost
polarization, leaving only the Schwarzian family in the
gravitational determinant. Nevertheless, the comparison of
the individual pole contributions reveals an important
spectral distinction: although the axisymmetric poles of both
polarization families approach zeros of the kinetic spectral
function, only the Schwarzian poles approach the branch point
of the logarithmic kernel controlling their contribution.
By resumming the exact finite-temperature spectrum, we show
that the coefficient of the logarithmic term originates
entirely from the accumulation of axisymmetric Schwarzian
bound-state poles near this branch point, whereas the
inverse-temperature term receives contributions from both
the continuous and discrete spectra.

Finally, we return to the question of the validity of perturbation theory in the extremal throat. By taking the near-horizon limit of the two polarization families, we recover the Schwarzian and rotational zero modes obtained in previous near-horizon analyses. Although both families are normalizable with respect to the Hermitian norm defined directly in the extremal throat, only the Schwarzian zero modes are normalizable with respect to the radial norm inherited from the full BTZ geometry. From the perspective of the full spectral problem, the Schwarzian zero modes originate from bound states, whereas the rotational zero modes originate from scattering resonances. This distinction provides a physical explanation for their different behavior under near-horizon perturbation theory: normalizability with respect to the intrinsic Hermitian norm of the extremal throat does not guarantee that a zero mode originates from a discrete eigenstate of the full gravitational kinetic operator to which conventional eigenvalue perturbation theory can be applied.

This paper is the first of two. In Part II of this work
\cite{PartII}, we will build on the spectral results
obtained here to establish a systematic prescription
for recovering the physics missed by conventional
perturbation theory in the extremal throat. In particular,
we will revisit the rotational modes in the context of
modified boundary conditions \cite{Compere:2013bya} and
extend our analysis to spin-1 fluctuations, where the
corresponding scattering pole approaches the threshold
of the continuous spectrum. The latter example may also
shed light on the difficulties encountered in the
near-horizon analysis of Chern--Simons gauge modes in
AdS$_3$ supergravity \cite{Bac:2026eqj}.

This paper is organized as follows. In Sec.~\ref{sec:toy},
we introduce the scattering-theory framework and illustrate
the Levinson transition using a quantum-mechanical model
with real and complex Robin boundary conditions.
In Sec.~\ref{sec:BTZ}, we review the Euclidean sections
of BTZ and derive the scalar one-loop partition function
from scattering data, making contact with the DHS formula.
In Sec.~\ref{sec:graviton}, we extend this analysis to
spinning fields and identify the Schwarzian and rotational
poles. In Sec.~\ref{sec:normalizability}, we construct
their tensor profiles and examine their normalizability
in both the full geometry and the extremal throat.
In Sec.~\ref{sec:OneLoop}, we account for the cancellations
between the graviton and ghost sectors, establish the
Levinson theorem at one loop, and determine the spectral
origin of the Schwarzian prefactor. We conclude with a
discussion of our results and future directions in
Sec.~\ref{sec:discussion}.

\section{Quantum-mechanical toy model and spectral measure}
\label{sec:toy}

Our aim in this section is to understand the spectral mechanisms underlying nearly gapless gravitational modes in terms of familiar concepts from quantum-mechanical scattering theory. To this end, we first introduce the scattering-theory framework and its connection to one-loop partition functions. We then consider a simple quantum-mechanical model that allows us to isolate and distinguish the relevant spectral phenomena independently of the complications of gravitational fluctuations. In the subsequent sections, we will examine how these phenomena are realized in BTZ and identify the additional subtleties arising from the gravitational nature of the problem.

\subsection{Scattering theory}
\label{sec:scatt}
Consider a one-dimensional quantum-mechanical operator $H$, whose 
spectrum is determined by the eigenvalue problem
\begin{equation}
    H\psi=E\psi~.
\end{equation}
In general, the spectrum may contain both discrete and continuous 
eigenvalues. Accordingly, the one-loop partition function associated 
with $H$ can be written as
\begin{align}
    \log Z_{\rm 1-loop}
    &=-\frac{1}{2}\log\det H \nonumber\\
    &=-\frac{1}{2}\sum_j\log E_j
    -\frac{1}{2}\int_{E_{\rm th}}^\infty
    dE\,\rho_E(E)\log E~,
\end{align}
where $E_j$ denotes the discrete eigenvalues, $E_{\rm th}$ is the 
threshold of the continuous spectrum, and $\rho_E(E)$ is the 
corresponding density of states.

In what follows, we consider an operator $H$ defined on the 
half-line that approaches $-d^2/dr^2+M^2$ sufficiently rapidly 
at large $r$. The continuous spectrum then starts at $E=M^2$ 
and can be parametrized as $E=\lambda^2+M^2$, with $\lambda\geq 0$ 
being the asymptotic momentum. Introducing the spectral measure 
$\rho(\lambda)d\lambda=\rho_E(E)dE$, the continuum contribution 
to the one-loop partition function becomes
\begin{equation}
    \log Z_{\rm cont}
    =-\frac{1}{2}\int_0^\infty d\lambda\,
    \rho(\lambda)\log(\lambda^2+M^2)~.
\end{equation}
As it stands, this expression is formal, since the density of 
states diverges in the infinite-volume limit. As we will see, 
this divergence can be removed by working with a relative 
partition function defined with respect to a reference operator.

The spectral measure $\rho(\lambda)$ can be determined
from scattering data. The solution satisfying the
boundary condition at $r=0$ behaves at large $r$ as
\begin{equation}
    \psi \sim e^{-i\lambda r}+S(\lambda)e^{i\lambda r}
    \propto \sin\big(\lambda r+\delta(\lambda)\big)~,
    \qquad S(\lambda)=-e^{2i\delta(\lambda)}~,
\end{equation}
where $S(\lambda)$ is the scattering matrix and
$\delta(\lambda)$ is the corresponding phase shift.
Introducing a Dirichlet wall at $r=R$, the boundary
condition $\psi(R)=0$ leads to the quantization condition
$\lambda_n R+\delta(\lambda_n)=n\pi$ for sufficiently
large $R$. The corresponding smooth density of states is
\begin{equation}
    \rho(\lambda)=\frac{dN}{d\lambda}
    =\frac{R}{\pi}+\frac{1}{\pi}\frac{d\delta}{d\lambda}~.
\end{equation}
The divergent Weyl contribution $R/\pi$ is independent
of the interaction and can be removed by subtracting
the density of states of a reference system with the
same asymptotic operator. The resulting relative density
of states is
\begin{equation}
\label{eq:spectralU}
    \mu(\lambda)=\lim_{R\to\infty}(\rho-\rho_{\rm ref})
    =\frac{1}{\pi}\frac{d(\delta-\delta_{\rm ref})}{d\lambda}
    =\frac{1}{2\pi i}\partial_\lambda\log S_{\rm rel}~,
    \qquad S_{\rm rel}=\frac{S}{S_{\rm ref}}~.
\end{equation}
This relation is known as the Krein--Friedel--Lloyd
formula \cite{Krein:1953,Friedel:1952,Lloyd:1967}.

Having removed the infinite-volume contribution to the density 
of states, we can now return to the one-loop partition function. 
Defining the relative partition function as 
$Z_{\rm 1-loop}^{\rm rel}=Z_{\rm 1-loop}/Z_{\rm 1-loop,ref}$, 
we obtain
\begin{equation}
\label{eq:relativeZ}
    \log Z^{\rm rel}_{\rm 1-loop}
    =-\frac{1}{2}\int_0^\infty d\lambda\,
      \mu(\lambda)\log(\lambda^2+M^2)
      +(\text{bound states})~,
\end{equation}
where the last term accounts for the discrete spectrum of $H$, 
including the subtraction of any bound-state contribution from 
the reference operator. The continuum contribution to the relative 
one-loop partition function is thus entirely determined by the 
scattering data.

Since $\mu(\lambda)$ is the logarithmic derivative of
$S_{\rm rel}$, the poles and zeros of the meromorphically
continued scattering matrix give rise to simple poles
of $\mu$, with residues of opposite sign. This paper is
about those poles: we ask where they are located, how
they move as the parameters of the system are varied,
and under what circumstances their motion gives rise
to non-analytic behavior in the one-loop partition
function. Before addressing the BTZ black hole, we
illustrate the underlying mechanism in a simple
quantum-mechanical model. From now on, we drop the
label ``relative'' in the one-loop partition function.

\subsection{Half-line free particle with Robin boundary conditions}
\label{sec:toyModel}

The simplest setting in which we can study the motion of a 
scattering pole is a free particle on the half-line with Robin 
boundary conditions. In this model, the nontrivial scattering 
data arise entirely from the boundary condition rather than 
from a bulk potential. We consider the operator
\begin{equation}
\label{eq:Htoy}
    H=-\frac{d^2}{dr^2}+M^2~, \qquad r>0~,
\end{equation}
with $M>0$, subject to the Robin boundary condition $ \psi'(0)=-\gamma\psi(0)$ with $\gamma\in\mathbb{R}$. As a reference system, we take the same operator with a 
Dirichlet boundary condition, $\psi(0)=0$. The reference system 
has a continuous spectrum $E=\lambda^2+M^2$, with eigenfunctions 
$\psi_0=\sin(\lambda r)$, $\lambda>0$, and its S-matrix is 
$S_{\rm ref}=-1$.

The solution of the eigenvalue problem associated with 
\eqref{eq:Htoy} satisfying the Robin boundary condition is
\begin{equation}
    \psi=\cos(\lambda r)-\frac{\gamma}{\lambda}
    \sin(\lambda r)~.
\end{equation}
From its asymptotic behavior, we read off the corresponding 
phase shift and S-matrix,
\begin{equation}
\label{eq:RobinScatteringMatrix}
    \cot\delta(\lambda)=-\frac{\gamma}{\lambda}~,
    \qquad S(\lambda)=\frac{\lambda+i\gamma}{\lambda-i\gamma}~.
\end{equation}
For $\gamma\neq 0$, the S-matrix has a single pole and a single 
zero, located at
\begin{equation}
    \lambda_{\rm pole}=i\gamma~,\qquad
    \lambda_{\rm zero}=-i\gamma~.
\end{equation}
As discussed in the previous subsection, both singularities 
give rise to poles of the spectral measure $\mu(\lambda)$.

To understand the physical meaning of these poles, recall that 
the complex $\lambda$-plane uniformizes the two-sheeted energy 
surface associated with $E=\lambda^2+M^2$. The upper half-plane, 
${\rm Im}\,\lambda>0$, corresponds to the physical sheet, where 
a pole of the S-matrix on the positive imaginary axis represents 
a bound state. The lower half-plane, ${\rm Im}\,\lambda<0$, 
corresponds to the second sheet, where poles of the S-matrix 
represent resonances or, when they lie on the negative imaginary 
axis as in the present model, virtual (antibound) states \cite{Dyatlov:2019, zworski2017}.

We can now follow the motion of the scattering pole as the
Robin parameter $\gamma$ is varied:
\begin{itemize}
    \item For $\gamma<0$, the pole lies on the negative imaginary
    axis and represents a virtual state. The outgoing wave
    function grows as $\psi\sim e^{|\gamma|r}$ and is therefore
    not normalizable. The corresponding resonance energy
    $E_{\rm res}=M^2-\gamma^2$ lies on the second sheet and
    does not belong to the spectrum of $H$.

    \item For $\gamma=0$, the pole and zero of the S-matrix
    coalesce at $\lambda=0$ and cancel. The boundary condition
    becomes Neumann, and the constant solution at the continuum
    threshold $E=M^2$ is a threshold resonance (or half-bound
    state).

    \item For $0<\gamma<M$, the pole lies on the positive
    imaginary axis and represents a normalizable bound state,
    $\psi\sim e^{-\gamma r}$, with energy $E=M^2-\gamma^2>0$.

    \item For $\gamma=M$, the bound-state eigenvalue vanishes
    and the corresponding fluctuation becomes a zero mode.

    \item For $\gamma>M$, the bound-state eigenvalue becomes
    negative, $E<0$, giving rise to a negative mode, which is
    not relevant to the present discussion.
\end{itemize}

The model thus exhibits two distinct phenomena: the emergence
of a bound state at $\gamma=0$ and the vanishing of its
eigenvalue at $\gamma=M$. Both will be important in
understanding the spectral origin of nearly gapless modes
in BTZ.

Using \eqref{eq:spectralU}, the spectral measure for
$\gamma\neq0$ becomes
\begin{equation}
\label{eq:RobinSpectralMeasure}
    \mu(\lambda)=\frac{1}{2\pi i}\left(
    \frac{1}{\lambda-\lambda_{\rm zero}}
    -\frac{1}{\lambda-\lambda_{\rm pole}}\right)
    =-\frac{\gamma}{\pi(\lambda^2+\gamma^2)}~.
\end{equation}
Notice that $\mu(\lambda)$ is even in $\lambda$ and changes
sign as the scattering pole crosses the continuum threshold.
The continuum contribution to the one-loop partition function
can therefore be written as
\begin{equation}
    I(M,\gamma)\equiv\log Z_{\rm cont}
    =-\frac{1}{4}\int_{\mathbb R}d\lambda\,
    \mu(\lambda)\log(\lambda^2+M^2)~,
\end{equation}
where we have extended the integration domain to the entire
real axis using the evenness of the integrand. Differentiating
with respect to $M$ at fixed $\gamma$, we obtain
\begin{equation}
    \frac{\partial I}{\partial M}
    =-\frac{M}{2}\int_{\mathbb R}d\lambda\,
    \frac{\mu(\lambda)}{\lambda^2+M^2}~.
\end{equation}
Evaluating the integral by residues and integrating back with
respect to $M$, with the integration constant fixed by requiring
$I(M,\gamma)-\frac{1}{2}\operatorname{sgn}(\gamma)\log M\to0$
as $M\to\infty$, we find
\begin{equation}
\label{eq:Iresidue}
    I(M,\gamma)=
    \begin{cases}
        -\dfrac{1}{2}\log(M+i\lambda_{\rm pole}),
        & \operatorname{Im}\lambda_{\rm pole}<0~,\\[6pt]
        +\dfrac{1}{2}\log(M-i\lambda_{\rm pole}),
        & \operatorname{Im}\lambda_{\rm pole}>0~.
    \end{cases}
\end{equation}
By linearity, a spectral measure consisting of a sum of such
pole pairs gives rise to a sum of contributions of the form
\eqref{eq:Iresidue}, with an appropriate regularization where
necessary. Upon exponentiation, this leads to a product
representation of the continuum determinant in terms of the
scattering poles.

For $\gamma<0$, there is no bound state, and the one-loop partition 
function receives contributions exclusively from the continuous 
spectrum. Nevertheless, the result can be expressed entirely in 
terms of the location of the virtual-state pole,
\begin{equation}
\label{eq:RobinResonanceDeterminant}
    Z_{\rm 1-loop}
    =\frac{1}{\sqrt{M+i\lambda_{\rm pole}}}
    =\frac{1}{\sqrt{M-\gamma}}~.
\end{equation}
In this sense, the result provides a simple quantum-mechanical 
analogue of the Denef--Hartnoll--Sachdev (DHS) formula: the 
contribution of the continuous spectrum to the functional 
determinant is encoded in the resonance data, even though the 
resonance itself is not an eigenstate of $H$ \cite{Denef:2009yy,Denef:2009kn}. In particular, 
the factor appearing in the one-loop partition function should 
not be interpreted as the Gaussian contribution of a discrete 
mode with energy $E_{\rm res}=M^2-\gamma^2$. Rather, it arises 
from the modification of the entire continuum density of states 
encoded by the virtual-state pole.

For $0<\gamma<M$, completeness of the spectral decomposition 
requires both the continuum and the bound-state contributions 
to the one-loop partition function,
\begin{equation}
    Z_{\rm 1-loop}=Z_{\rm cont}\cdot Z_{\rm b.s.}~.
\end{equation}
Combining the Gaussian contribution of the bound state with 
the continuum contribution obtained in \eqref{eq:Iresidue}, 
we find
\begin{equation}
    Z_{\rm 1-loop}
    =\underbrace{\sqrt{M+\gamma}}_{\rm continuum}
    \cdot
    \underbrace{\frac{1}{\sqrt{M^2-\gamma^2}}}_{\rm bound~state}
    =\frac{1}{\sqrt{M-\gamma}}~.
\end{equation}
Remarkably, the DHS-like representation of the one-loop
partition function in \eqref{eq:RobinResonanceDeterminant},
obtained for a virtual state at $\gamma<0$, remains unchanged
across the Levinson transition, even though its spectral
origin changes.

To understand how this occurs, recall that for $\gamma>0$
the relative spectral measure, $\mu(\lambda)=-\frac{\gamma}{\pi(\lambda^2+\gamma^2)}$ is negative, indicating a depletion of continuum states
relative to the reference system. The corresponding continuum
factor cancels the factor $(M+\gamma)^{-1/2}$ in the Gaussian
contribution of the bound state, leaving precisely the
contribution associated with the continuation of the original
virtual-state pole. Since the continuum factor depends on
$M-i\lambda_{\rm pole}=M+i\lambda_{\rm zero}$, it is naturally
associated with the mirror zero of the S-matrix. We will
refer to this relative continuum contribution as the
\emph{shadow} of the bound state.

Levinson's theorem \cite{Levinson:1949,Poliatzky:1992gn}
provides a precise interpretation of this redistribution of
spectral weight. For $\gamma\neq0$, the phase shifts at
threshold and at large momentum satisfy
\begin{equation}
    \delta(0^+)-\delta(\infty)
    =\pi\left(N_{\rm b}-\frac12\right)~,
\end{equation}
where $N_{\rm b}$ is the number of bound states. The factor
$\frac12$ arises from the large-momentum phase difference
between the Robin system and the Dirichlet reference. Indeed,
from $\cot\delta=-\gamma/\lambda$, the phase shift approaches
$\pi/2$ at large $\lambda$, while at threshold it approaches
$\pi$ for $\gamma>0$ and $0$ for $\gamma<0$.

Using \eqref{eq:spectralU}, we can express Levinson's theorem as
\begin{equation}
    \int_0^\infty d\lambda\,\mu(\lambda)
    =\frac{\delta(\infty)-\delta(0^+)}{\pi}
    =\frac12-N_{\rm b}~.
\end{equation}
Thus, the total relative spectral weight remains unchanged,
\begin{equation}
\label{eq:LevinsonWeight}
    N_{\rm b}+\int_0^\infty d\lambda\,\mu(\lambda)
    =\frac12~.
\end{equation}
As $\gamma$ changes from negative to positive, the number
of bound states increases from zero to one, while the
relative continuum spectral weight decreases from $1/2$
to $-1/2$. In this precise sense, one state is transferred
from the continuous spectrum to the discrete spectrum.

This redistribution also manifests itself in the one-loop
partition function. From \eqref{eq:Iresidue}, we find
\begin{equation}
    \lim_{\gamma\to0^-}\log Z_{\rm cont}
    =-\frac12\log M~,
    \qquad
    \lim_{\gamma\to0^+}\log Z_{\rm cont}
    =+\frac12\log M~.
\end{equation}
The resulting discontinuity is exactly compensated by the
contribution of the emerging bound state,
\begin{equation}
    \lim_{\gamma\to0^+}\log Z_{\rm b.s.}
    =-\frac12\log M^2=-\log M~.
\end{equation}
Consequently, for fixed $M>0$, the complete one-loop partition
function is analytic in $\gamma$ throughout the range
$\gamma<M$, including the threshold crossing at
$\gamma=0$.\footnote{
At $\gamma=0$, the Robin boundary condition becomes Neumann
and the S-matrix is constant, $S(\lambda)=1$. Although its
logarithmic derivative vanishes for $\lambda>0$, the half-level
shift relative to the Dirichlet reference gives rise to a
spectral weight of $\frac12$ localized at the continuum
threshold. Its contribution to the relative partition function
is $Z_{\rm 1-loop}(M,0)=M^{-1/2}$, in agreement with the limit
from either side.}

We refer to this redistribution of spectral weight between the
continuous and discrete spectra, induced by a scattering pole
crossing the continuum threshold, as a \emph{Levinson transition}.
It is a transition in the spectral decomposition of the partition
function rather than a singularity of the partition function itself.

\begin{figure}[t]
\centering

\begin{minipage}[t]{0.48\textwidth}
\centering
\resizebox{\linewidth}{!}{%
\begin{tikzpicture}[>=Stealth]

    \draw[->] (-2.0,0) -- (2.8,0)
        node[right] {${\rm Re}\,\lambda$};
    \draw[->] (0,-2.5) -- (0,2.6)
        node[above] {${\rm Im}\,\lambda$};

    \node[font=\footnotesize] at (-1.1,2.1)
        {physical sheet};
    \node[font=\footnotesize] at (-1.1,-2.2)
        {second sheet};

    \draw[->,very thick,red!70!black]
        (0,-0.9) -- (0,1.35);

    \draw[thick,red!70!black,fill=white]
        (0,-0.9) circle (0.09);
    \node[anchor=west,font=\footnotesize,
          red!70!black] at (0.15,-0.9)
        {virtual state};

    \fill[red!70!black] (0,1.5) circle (0.09);
    \node[anchor=west,font=\footnotesize,
          red!70!black] at (0.15,1.5)
        {bound state};

    \draw[thick,blue!70!black]
        (-0.09,-1.59)--(0.09,-1.41)
        (-0.09,-1.41)--(0.09,-1.59);

    \node[anchor=west,font=\footnotesize,
          blue!70!black] at (0.15,-1.6)
        {shadow};

    \draw[densely dotted,blue!70!black,<->]
        (-0.25,1.45) to[bend right=45]
        node[midway,left,font=\footnotesize] {mirror}
        (-0.25,-1.45);

    \node[anchor=west,font=\footnotesize]
        at (0.15,0.22) {$\lambda=0$};

\end{tikzpicture}%
}

\smallskip
{\small (a) Motion of the scattering pole}
\end{minipage}
\hfill
\begin{minipage}[t]{0.48\textwidth}
\centering
\resizebox{\linewidth}{!}{%
\begin{tikzpicture}[>=Stealth]

    \draw[->] (-2.0,0) -- (3.0,0)
        node[right] {$\gamma$};
    \draw[->] (-2.0,-0.3) -- (-2.0,4.0)
        node[above] {$E$};

    \draw[dashed,gray] (-2.0,3.2) -- (2.8,3.2);
    \node[left] at (-2.0,3.2) {$M^2$};
    \node[left] at (-2.0,0) {$0$};

    \node[font=\footnotesize,anchor=south]
        at (0.5,3.2) {continuum threshold};

    \draw[densely dotted,gray] (0,0) -- (0,3.2);
    \draw[densely dotted,gray] (2.5,0) -- (2.5,3.2);

    \node[below] at (0,0) {$0$};
    \node[below] at (2.5,0) {$M$};

    \draw[thick,dashed,red!70!black,
          domain=-1.8:0,samples=100]
        plot (\x,{3.2*(1-(\x/2.5)^2)});

    \node[font=\footnotesize,red!70!black,
          align=center] at (-1.1,1.65)
        {resonance\\energy};

    \draw[very thick,red!70!black,
          domain=0:2.5,samples=100]
        plot (\x,{3.2*(1-(\x/2.5)^2)});

    \node[font=\footnotesize,red!70!black,
          align=center] at (1.9,2.7)
        {bound\\state};

    \draw[thick,red!70!black,fill=white]
        (0,3.2) circle (0.07);

    \fill[red!70!black] (2.5,0) circle (0.07);

    \node[font=\footnotesize,align=center]
        at (0,-0.7) {Levinson\\transition};

    \node[font=\footnotesize,align=center]
        at (2.5,-0.7) {zero\\mode};

\end{tikzpicture}%
}

\smallskip
{\small (b) Evolution of the energy}
\end{minipage}

\caption{Two complementary descriptions of the Levinson transition
in the Robin toy model.
(a) As $\gamma$ increases, the scattering pole
$\lambda_{\rm pole}=i\gamma$ moves from the second sheet to the
physical sheet through the continuum threshold. After the transition,
the zero of the S-matrix at
$\lambda_{\rm zero}=-\lambda_{\rm pole}$ encodes the continuum
shadow of the bound state.
(b) The dashed curve represents the resonance energy
$E_{\rm res}=M^2-\gamma^2$ for $\gamma<0$, which is not an eigenvalue
of $H$, while the solid curve represents the bound-state eigenvalue
$E=M^2-\gamma^2$ for $\gamma>0$. The Levinson transition at
$\gamma=0$ must be distinguished from the emergence of a zero
mode at $\gamma=M$. The former rearranges the spectral
decomposition of the one-loop partition function, whereas the
latter gives rise to a singularity in the partition function itself.}
\label{fig:levinson}
\end{figure}
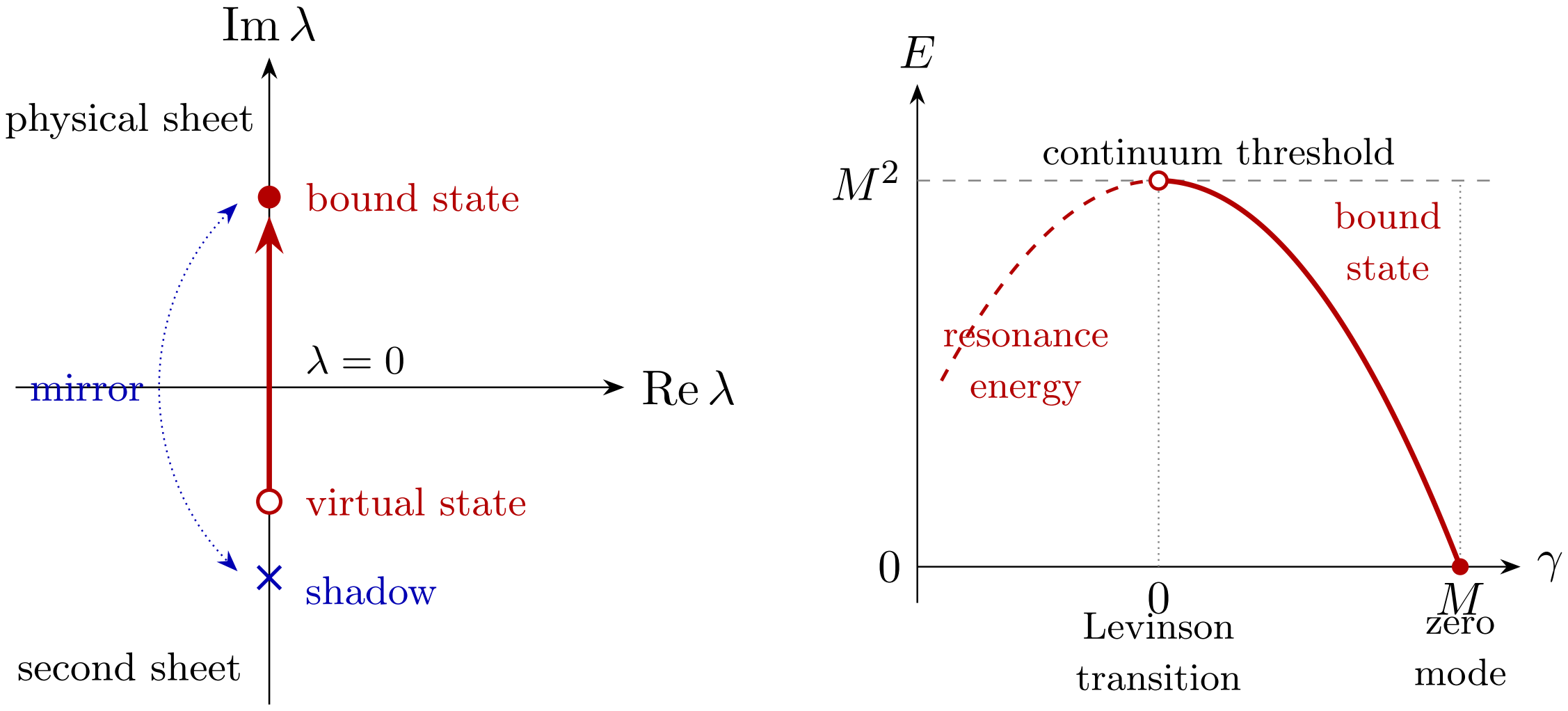

The two panels of Figure~\ref{fig:levinson} illustrate the
distinction between the Levinson transition and the emergence
of a zero mode. Unlike the transition at $\gamma=0$, the
vanishing of the bound-state eigenvalue at $\gamma=M$ gives
rise to a singularity in the one-loop partition function,
\begin{equation}
    \log Z_{\rm 1-loop}
    =-\frac12\log(M-\gamma)~,
    \qquad \gamma\to M^-~.
\end{equation}

\paragraph{Complex Robin parameter.}

The connection between the motion of the scattering pole
and the emergence of a bound state does not rely on the
self-adjointness of the operator. To illustrate this,
consider a complex Robin parameter
$\gamma=\gamma_R+i\gamma_I$, with $\gamma_I\neq0$.
Integration by parts gives
\begin{equation}
\label{eq:RobinFlux}
    \langle\phi,H\psi\rangle-\langle H\phi,\psi\rangle
    =
    -2i\gamma_I\,\bar\phi(0)\psi(0)~,
\end{equation}
so the operator is no longer self-adjoint. Nevertheless,
we continue the operator while retaining the Hilbert space
$L^2(\mathbb R_+,dr)$ of the original problem.

The nonvanishing boundary flux manifests itself in the
loss of unitarity of the S-matrix
\eqref{eq:RobinScatteringMatrix}. However, the relation
$S(\lambda)S(-\lambda)=1$ remains valid, so the scattering
pole and zero are still related by reflection through
the origin. The scattering pole now moves away from
the imaginary axis,
$\lambda_{\rm pole}=i\gamma=-\gamma_I+i\gamma_R$.
The corresponding solution satisfies
\begin{equation}
\label{eq:ComplexRobinState}
    \psi_{\rm pole}(r)=e^{-\gamma r}~,
    \qquad
    H\psi_{\rm pole}=(M^2-\gamma^2)\psi_{\rm pole}~,
\end{equation}
and is square-integrable whenever
\begin{equation}
\label{eq:ComplexRobinNorm}
    \|\psi_{\rm pole}\|^2
    =
    \int_0^\infty dr\,e^{-2\gamma_R r}
    =
    \frac{1}{2\gamma_R}~,
    \qquad \gamma_R>0~.
\end{equation}
Thus, despite the complex nature of its eigenvalue,
the pole in the upper half-plane still represents a
bound state, whereas the pole in the lower half-plane
represents a resonance.

Notice that the Hermitian norm \eqref{eq:ComplexRobinNorm}
must now be distinguished from the bilinear pairing,
\begin{equation}
\label{eq:ComplexRobinBilinear}
    \int_0^\infty dr\,\psi_{\rm pole}^2
    =
    \frac{1}{2\gamma}~,
    \qquad \gamma_R>0~.
\end{equation}
While the two coincide for real $\gamma$, the latter
is the analytic continuation of the real norm and does
not define a positive-definite norm. Although both
integrals converge under the same condition in this
example, the convergence of the bilinear pairing does
not, in general, establish square-integrability.

For complex $\gamma$, the spectral measure
\eqref{eq:RobinSpectralMeasure} remains even in $\lambda$,
owing to the reflection symmetry between the scattering
pole and zero, but is no longer generally real.
Nevertheless, the continuum contribution \eqref{eq:Iresidue}
and the integrated spectral weight relation
\eqref{eq:LevinsonWeight} remain valid on either side of
the crossing, with the sign of $\gamma$ replaced by that
of $\gamma_R$. Consequently, the representation
\eqref{eq:RobinResonanceDeterminant} of the one-loop
partition function remains valid across the Levinson
transition.

Unlike in the self-adjoint problem, the scattering pole
now crosses the real axis away from the continuum threshold
at $\lambda=0$. The crossing occurs at $\lambda=-\gamma_I$,
corresponding to an energy $E=M^2+\gamma_I^2$ in the
interior of the continuum. This more general realization
of the Levinson transition will be relevant for gravitational
fluctuations in complex Euclidean BTZ.

\vspace{5mm}

We now extend this scattering-theoretic description to gravitational fluctuations around the BTZ black hole. We begin with the scalar radial problem, which provides the necessary ingredients to construct the graviton spectral measure and study the spectral origin of nearly gapless modes.


\section{The spectral measure of Euclidean BTZ}
\label{sec:BTZ}

We first review the Euclidean rotating BTZ black hole and its
one-loop partition function, emphasizing the distinction between
its real and complex sections and the role of the latter in
taking the near-extremal limit. We then review the scalar spectral
measure derived in \cite{Kapec:2024zdj} and recover the scalar DHS
formula from the scattering poles using the results of
Section~\ref{sec:toyModel}. The scalar field provides a reference
case in which no Levinson transition occurs, while its spectral
measure constitutes the basic building block for the construction
of the graviton and ghost spectral measures in the subsequent
sections.

\subsection{The BTZ black hole and its one-loop partition function}
\label{sec:subBTZ}

The Lorentzian rotating BTZ black hole metric \cite{Banados:1992wn, Banados:1992gq} is
\begin{equation}
    ds^2=-f(r)dt^2+\frac{dr^2}{f(r)}
    +r^2\Big(d\phi-\frac{r_+r_-}{r^2}dt\Big)^2~,
    \qquad f(r)=\frac{(r^2-r_+^2)(r^2-r_-^2)}{r^2}~,
\end{equation}
where we set the AdS radius to one, $\ell_{\rm AdS}=1$, and take
$\phi\sim\phi+2\pi$. After Wick rotating $t=-i\tau$, we introduce the
coordinate transformation
\begin{equation}
\label{eq:Coord}
    \tanh^2\xi=\frac{r^2-r_+^2}{r^2-r_-^2}~,
    \qquad T_E=r_+\tau-ir_-\phi~,
    \qquad \Phi=r_+\phi+ir_-\tau~,
\end{equation}
to obtain the Euclidean metric \cite{Birmingham:2001pj, Datta:2011za}
\begin{equation}
\label{eq:BTZmetrics}
    ds^2=d\xi^2+\sinh^2\xi\,dT_E^2+\cosh^2\xi\,d\Phi^2~.
\end{equation}
Smoothness at $\xi=0$ requires $T_E\sim T_E+2\pi$ at fixed $\Phi$,
which gives the thermal identification
$(\tau,\phi)\sim(\tau+\beta,\phi-i\Omega_H\beta)$ with $\beta=1/T$.
The black hole temperature and angular potential are
\begin{equation}
    T=\frac{r_+^2-r_-^2}{2\pi r_+}~,
    \qquad \Omega_H=\frac{r_-}{r_+}~.
\end{equation}
Meanwhile, the angular periodicity $\phi\sim\phi+2\pi$ induces the
identification $(T_E,\Phi)\sim(T_E-2\pi i r_-,\Phi+2\pi r_+)$. We now introduce the left- and right-moving temperatures
\begin{equation}
    T_L=\frac{r_+-r_-}{2\pi}~,
    \qquad T_R=\frac{r_++r_-}{2\pi}~,
\end{equation}
which satisfy
\begin{equation}
\label{eq:BTZTemperatureRelation}
    \frac{2}{T}=\frac{1}{T_L}+\frac{1}{T_R}~.
\end{equation}
The Euclidean geometry is a real solid torus if we set
$r_-=i\sigma r_+$ with $\sigma\in\mathbb R$. On this section,
$T_L=\overline{T_R}$, so that one cannot take $T_L\to0$ while
keeping $T_R$ finite. To access the physical near-extremal limit,
we instead take $r_-$ to be real, in which case $T_L$ and $T_R$
are real and independent, and the Euclidean geometry becomes
complex through its identifications
\cite{Brown:1990fk, Ghosh:2019rcj, Kapec:2024zdj,
Kontsevich:2021dmb, Witten:2021nzp}.

To illustrate the significance of this distinction, it is
useful to compare the thermodynamic behavior of BTZ in the
Cardy limit, which can be taken on the real Euclidean section,
with the near-extremal limit, which requires the complex
Euclidean section. For this purpose, we recall the BTZ
partition function
\cite{Maloney:2007ud, Giombi:2008vd, David:2009xg}
\begin{equation}
\label{eq:BTZPartitionFunction}
    Z_{\rm BTZ}=
    (q_Lq_R)^{-c/24}
    \underbrace{
    \prod_{n=2}^{\infty}\frac{1}{1-q_L^n}
    \prod_{n=2}^{\infty}\frac{1}{1-q_R^n}
    }_{Z_{\rm 1-loop}}~,
    \qquad q_{L,R}=e^{-4\pi^2T_{L,R}}~,
\end{equation}
where $Z_{\rm 1-loop}$ denotes the one-loop contribution
and $c$ is the Brown--Henneaux central charge
\cite{Brown:1986nw}.

The grand-canonical entropy is
$S=(1+T\partial_T)\log Z_{\rm BTZ}$, with the derivative
taken at fixed $\Omega_H$. Since
\begin{equation}
    T_L=\frac{T}{1+\Omega_H}~,
    \qquad T_R=\frac{T}{1-\Omega_H}~,
\end{equation}
we have $\left.T\partial_T\right|_{\Omega_H}
=T_L\partial_{T_L}+T_R\partial_{T_R}$.
The entropy therefore decomposes into classical, left-moving,
and right-moving contributions,
\begin{equation}
    S=\frac{\pi c r_+}{3}+s(T_L)+s(T_R)~,
\end{equation}
where
\begin{equation}
\label{eq:BTZChiralEntropy}
    s(T_{L,R})
    =\sum_{n\geq2}\left[
    -\log(1-e^{-a_n^{L,R}})
    -\frac{a_n^{L,R}}{e^{a_n^{L,R}}-1}
    \right]~,\quad
    a_n^{L,R}=4\pi^2nT_{L,R}~.
\end{equation}

On the real Euclidean section, the Cardy limit can be accessed
by taking $r_+$ large, so that
$\operatorname{Re}T_L=\operatorname{Re}T_R\gg1$.
In this regime, the one-loop correction to the grand-canonical
entropy is exponentially suppressed, as follows directly from
the above expression. The same suppression holds on the complex
Euclidean section when both chiral temperatures are large.
The absence of logarithmic corrections to the grand-canonical
entropy does not, however, imply their absence in the
microcanonical ensemble. As discussed in \cite{Sen:2012dw},
such corrections arise from the Gaussian integration around
the saddle point of the inverse Laplace transform relating
the two ensembles.

The situation is different in the near-extremal limit,
where we send $T_L\to0$ at fixed $T_R$, so that
$T\simeq2T_L$. As discussed above, this limit can be taken
only on the complex Euclidean section. Using the modular
properties of the Dedekind eta function, the left-moving
one-loop partition function behaves as
\cite{Ghosh:2019rcj, Kapec:2024zdj}
\begin{equation}
\label{eq:BTZLowTemperatureAsymptotics}
    \log Z_L^{\rm 1-loop}
    =\frac{1}{24T_L}+\frac32\log T_L+C
    +\mathcal O(T_L)~,
\end{equation}
where $C$ is temperature independent. The inverse-temperature
term is annihilated by the entropy operator
$1+T_L\partial_{T_L}$, leaving
\begin{equation}
    s(T_L)=\frac32\log T_L+\widetilde C
    +\mathcal O(T_L)~,
\end{equation}
with $\widetilde C$ another temperature-independent constant.
Thus, unlike the logarithmic correction discussed above in
the Cardy limit, the near-extremal logarithmic correction is
already present in the grand-canonical partition function.

The logarithmic coefficient can also be recovered formally
from the entropy expression in \eqref{eq:BTZChiralEntropy}.
For $a_n^L\ll1$, the summand behaves as
\begin{equation}
    -\log(1-e^{-a_n^L})
    -\frac{a_n^L}{e^{a_n^L}-1}
    =-\log a_n^L-1+\mathcal O(a_n^L)~.
\end{equation}
Thus, the logarithmic part of the expansion is
\begin{equation}
\label{eq:BTZFormalLogCorrection}
    -\sum_{n\geq2}\log a_n^L
    =-\log T_L\sum_{n\geq2}1
    -\sum_{n\geq2}\log(4\pi^2n)~.
\end{equation}
Using zeta regularization,
$\sum_{n\geq2}1=\zeta(0)-1=-3/2$, we obtain the term
$\frac32\log T_L$, or equivalently $\frac32\log T$
up to a temperature-independent constant.

The above expansion is valid for the low-lying modes,
for which $a_n^L\ll1$, but not for the high-lying modes,
for which $a_n^L\gtrsim1$. Indeed, although $a_n^L\to0$
at fixed $n$ as extremality is approached, it remains
finite for $n\sim T_L^{-1}$. The low-temperature expansion
is therefore not uniform over the entire tower.

The same zeta-regularized sum appears in the calculation
based on the near-horizon geometry of BTZ
\cite{Kolanowski:2024zrq, Acito:2025hka, Bac:2026eqj,
Kapec:2024zdj, Despontin:2026xzg}. The Schwarzian zero
modes of the extremal BTZ throat acquire nonzero eigenvalues
as the geometry is deformed away from extremality,
\begin{equation}
    \delta\Lambda_k=\frac{|k|T}{32r_0}~,
    \qquad |k|\geq2~,
\end{equation}
where $r_0$ is the extremal horizon radius. Their contribution
to the one-loop partition function is
\begin{equation}
\label{eq:SchwarzianPerturbativeDeterminant}
    \delta\log Z_{\rm 1-loop}
    \simeq-\frac12\sum_{|k|\geq2}\log\delta\Lambda_k
    =-\sum_{k\geq2}\log\delta\Lambda_k
    =\frac32\log T+\mathcal O(1)~.
\end{equation}
The perturbative calculation faces the same difficulty:
the eigenvalue expansion is performed at fixed Matsubara
number, whereas the sum extends over arbitrarily large
Matsubara numbers. Although zeta regularization reproduces
the logarithmic coefficient of the exact result, it remains
to understand how this coefficient emerges from the exact
finite-temperature spectrum.

In the near-horizon computation, the logarithmic correction originates from a discrete tower of modes obtained by perturbatively lifting the normalizable Schwarzian zero modes of the extremal throat. On the other hand, in \cite{Kapec:2024zdj}, the one-loop partition function is reconstructed entirely from the continuous spectrum of the gravitational kinetic operators on the real Euclidean section of BTZ, where the graviton kinetic operator has no point spectrum at any temperature \cite{Acosta:2021oqt, Camporesi:1994ga}. Using the quasinormal-mode representation of the determinant, the same logarithmic correction is recovered upon continuing to the complex Euclidean section and taking the near-extremal limit.

At first sight, these two spectral descriptions may seem contradictory. However, the analytic continuation of the quasinormal-mode representation of the determinant does not, by itself, determine whether the spectrum of the continued kinetic operator remains purely continuous. This motivates an analysis of the radial spectral problem directly on the complex Euclidean section. In particular, we would like to understand whether the discrete tower appearing in the near-horizon calculation can be identified within the spectrum of the full BTZ geometry at finite temperature, and what its spectral origin tells us about the validity of near-horizon perturbation theory.

\subsection{Scalar spectral measure}
\label{sec:scalar}

Before considering gravitational fluctuations, we review the
scalar spectral measure in Euclidean BTZ and show how the one-loop
partition function can be obtained directly using the results of
Section~\ref{sec:toyModel}.

Consider a scalar field $\Psi$ in Euclidean BTZ satisfying
$-\nabla^2\Psi=E\Psi$. A mode $e^{-i\omega\tau+il\phi}$ is
single-valued under the identifications if $l\in\mathbb Z$ and the
Matsubara frequency is $\omega=\omega_{kl}=2\pi kT-il\Omega_H$,
with $k\in\mathbb Z$ \cite{Castro:2017mfj, Kapec:2024zdj}. In the adapted coordinates introduced in
\eqref{eq:Coord}, we have
\begin{equation}
\label{eq:BTZFourierModes}
    e^{-i\omega_{kl}\tau+il\phi}=e^{-ikT_E-ik_-\Phi}~,
    \qquad k_-=ik\Omega_H-\frac{l}{r_+}~,
\end{equation}
so the Fourier mode is characterized by $(k,k_-)$. We will also
use the light-cone coordinates $T_E=(w+\bar w)/2$ and
$\Phi=(w-\bar w)/(2i)$. For $k\geq0$, the Fourier mode takes the form
\begin{equation}
\label{eq:lightcone}
    e^{-ikT_E-ik_-\Phi}
    =e^{-\frac{i}{2}vw-\frac{i}{2}u\bar w}~,
    \qquad u=k+ik_-~, \qquad v=k-ik_-~.
\end{equation}
The momenta conjugate to $\bar w$ and $w$ in
\eqref{eq:lightcone} are $u/2$ and $v/2$, respectively.
For later convenience, we extend the definitions of $u$ and $v$
to either sign of $k$ as follows:
\begin{align}
    u=u_{kl}&=|k|(1-\Omega_H)-i\frac{\epsilon_k l}{r_+}~,\label{eq:ChiralMomentumU}\\
    v=v_{kl}&=|k|(1+\Omega_H)+i\frac{\epsilon_k l}{r_+}~,\label{eq:ChiralMomentumV}
\end{align}
where $\epsilon_k=\operatorname{sgn}(k)$ for $k\ne0$ and
$\epsilon_0=1$. In general, $u+v=2|k|$ and $uv=k^2+k_-^2$.

\paragraph{Radial problem.}
Using the metric \eqref{eq:BTZmetrics}, the radial equation is
\begin{equation}
    -\frac{1}{\sqrt g}(\sqrt g\,R')'
    +\left(\frac{k^2}{\sinh^2\xi}
    +\frac{k_-^2}{\cosh^2\xi}\right)R=ER~.
\end{equation}
Introducing the rescaled radial function
$\chi=(\sqrt g)^{1/2}R$, with $\sqrt g=\sinh\xi\cosh\xi$,
we can bring this equation into the form of a one-dimensional
Schr\"odinger problem on the half-line,
\begin{equation}
\label{eq:scalarSchrodinger}
    -\chi''+V_{kl}(\xi)\chi=\lambda^2\chi~,
    \qquad E=1+\lambda^2~,
\end{equation}
where the effective potential is
\begin{equation}
    V_{kl}(\xi)=
    \frac{k^2-\frac14}{\sinh^2\xi}
    +\frac{k_-^2+\frac14}{\cosh^2\xi}~.
\end{equation}
Since the potential vanishes at large $\xi$, the asymptotic
solutions are plane waves $\chi\sim e^{\pm i\lambda\xi}$,
or equivalently $R\sim e^{-\xi}e^{\pm i\lambda\xi}$.
The continuum spectrum is therefore parametrized by
$\lambda\in\mathbb R$, with threshold at $E=1$.

On the real Euclidean section, $k_-$ is real and the radial
operator, with the regularity condition at $\xi=0$, is
self-adjoint. On the complex Euclidean section, the effective
potential becomes generically complex and the radial operator
is no longer generically self-adjoint, although the asymptotic
free-wave problem remains unchanged.

For a field of mass $m^2=\Delta(\Delta-2)$, the continuum
eigenvalues of $-\nabla^2+m^2$ are
\begin{equation}
\label{eq:variableX}
    \lambda^2+x^2~, \qquad x=\Delta-1~.
\end{equation}
The solution regular at $\xi=0$ is \cite{Birmingham:2001pj, Kapec:2024zdj}
\begin{equation}
    R(\xi)=\tanh^{|k|}\xi\,
    \operatorname{sech}^{1+i\lambda}\xi\;
    {}_2F_1\!\left(
    \frac{1+i\lambda+u}{2},\frac{1+i\lambda+v}{2};
    1+|k|;\tanh^2\xi\right)~.
\end{equation}
Using the hypergeometric connection formula at large $\xi$,
we obtain
\begin{equation}
    R(\xi)\sim
    \mathcal F(\lambda)e^{-\xi}e^{-i\lambda\xi}
    +\mathcal F(-\lambda)e^{-\xi}e^{i\lambda\xi}~,
\end{equation}
with the Jost function $\mathcal F$ given by
\begin{equation}
    \mathcal F(\lambda)=
    \frac{\Gamma(1+|k|)}
    {\Gamma\!\left(\frac{1+u-i\lambda}{2}\right)
     \Gamma\!\left(\frac{1+v-i\lambda}{2}\right)}
    \mathcal F^{\rm Rind}(\lambda)~,
    \qquad
    \mathcal F^{\rm Rind}(\lambda)
    =2^{1+i\lambda}\Gamma(-i\lambda)~.
\end{equation}
The Rindler factor $\mathcal F^{\rm Rind}$ is independent of
the Fourier labels $(k,l)$ and of the black hole parameters \cite{Borthwick:2016, Law:2022zdq}.
The zeros of the BTZ factor
$\mathcal F^{\rm BTZ}=\mathcal F/\mathcal F^{\rm Rind}$
give the outgoing pole families of the relative scattering
matrix \cite{Diaz:2008iv, Aros:2009pg, Keeler:2019wsx},
\begin{equation}
\label{eq:scalarResonances}
    \lambda^a_{nkl}=-i(a_{kl}+2n+1)~,
    \qquad a\in\{u,v\}~, \qquad n\geq0~.
\end{equation}
On the complex Euclidean section with $0\leq\Omega_H<1$,
we have
\begin{equation}
    \operatorname{Im}\lambda^a_{nkl}\leq
    -\big(1+|k|(1-\Omega_H)\big)~.
\end{equation}
Recall from Section~\ref{sec:toyModel} that a bound state
corresponds to a zero of the incoming Jost coefficient
in the upper half of the complex $\lambda$-plane. Since
the scalar poles satisfy
$\operatorname{Im}\lambda^a_{nkl}\leq-1$ even in the
extremal limit, they remain scattering resonances
throughout the physical temperature range. Consequently,
there are no scalar bound states or Levinson transitions.

\paragraph{Spectral measure and quasinormal modes.}
Subtracting the Rindler contribution amounts to using the
relative scattering matrix
\begin{equation}
    S_{\rm rel}(\lambda)=
    \frac{\mathcal F^{\rm BTZ}(-\lambda)}
         {\mathcal F^{\rm BTZ}(\lambda)}~.
\end{equation}
As in Section~\ref{sec:toyModel}, the spectral measure is
obtained from its logarithmic derivative
\cite{Kapec:2024zdj},
\begin{equation}
\label{eq:scalarSpectralMeasure}
    \mu_{kl}(\lambda)
    =\frac{1}{2\pi i}\partial_\lambda
    \log S_{\rm rel}(\lambda)
    =\frac{1}{2\pi i}\left[
    \sum_{a=u,v}\sum_{n\geq0}\left(
    \frac{1}{\lambda+\lambda^a_{nkl}}
    -\frac{1}{\lambda-\lambda^a_{nkl}}
    -\frac{i}{n+1}\right)+2i\gamma\right]~,
\end{equation}
where $\gamma$ is Euler's constant. Each resonance gives
rise to a pair of poles in the spectral measure, precisely
as in the toy model. The term $-i/(n+1)$ makes the overtone
sum converge at fixed $\lambda$. This term and the
Euler-constant term are independent of both $\lambda$ and
the Fourier labels $(k,l)$.

Even when the radial operator is not self-adjoint, the relative scattering matrix still satisfies $ S_{\rm rel}(-\lambda)=S_{\rm rel}(\lambda)^{-1}$,
which implies that $\mu_{kl}(-\lambda)=\mu_{kl}(\lambda)$,
although the spectral measure need not be real. Moreover, the spectral measure is independent of the scalar
mass or conformal dimension: it contains the scattering data
of the geometry, while the mass dependence enters through
the kinetic spectral function $\lambda^2+x^2$ introduced in
\eqref{eq:variableX}.

The Lorentzian quasinormal frequencies of a massive scalar
field are well known \cite{Cardoso:2001hn, Birmingham:2001pj},
\begin{equation}
    z^R_{nl}=-l-2\pi iT_R(2n+\Delta)~,
    \qquad
    z^L_{nl}=l-2\pi iT_L(2n+\Delta)~.
\end{equation}
Using the resonance positions \eqref{eq:scalarResonances},
we find that the resonances of the Euclidean radial
scattering problem, the Matsubara frequencies, and the
Lorentzian quasinormal frequencies are related by \cite{Denef:2009kn}
\begin{equation}
\label{eq:QNMdict}
    x+i\lambda^u_{nkl}
    =\frac{\omega_{|k|,\epsilon_k l}
    +iz^R_{n,\epsilon_k l}}{2\pi T_R}~,
    \qquad
    x+i\lambda^v_{nkl}
    =\frac{\omega_{|k|,\epsilon_k l}
    +iz^L_{n,\epsilon_k l}}{2\pi T_L}~.
\end{equation}
These relations will allow us to express the contribution
of each resonance to the spectral integral in terms of the
corresponding quasinormal frequency.

\paragraph{One-loop partition function.}
Since the spectral measure is even in $\lambda$, we can
express the one-loop partition function of a real scalar
as an integral over the entire real axis, as in
Section~\ref{sec:toyModel},
\begin{equation}
\label{eq:scalar1-loop}
    \log Z=-\frac{1}{4}\sum_{k,l\in\mathbb Z}
    \int_{\mathbb R}d\lambda\,
    \mu_{kl}(\lambda)\log(\lambda^2+x^2)~.
\end{equation}
For fixed $(k,l)$, the spectral integral in
\eqref{eq:scalar1-loop} diverges. We therefore differentiate
with respect to $x$, as in the toy model of
Section~\ref{sec:toyModel}. Truncating the overtone sum at
$n=N$, the spectral measure contains the mode-independent
term
\begin{equation}
    C_N=\frac{1}{\pi}
    \left(\gamma-\sum_{n=0}^N\frac{1}{n+1}\right)~,
\end{equation}
whose contribution to the derivative of the partition
function is
\begin{equation}
    -\frac14 C_N\int_{\mathbb R}d\lambda\,
    \frac{2x}{\lambda^2+x^2}
    =-\frac{\pi C_N}{2}~,
    \qquad x>0~.
\end{equation}

The remaining pole pairs give the same integral as in the
toy model, with the identification $M\to x$ and
$\lambda_{\rm pole}\to\lambda^a_{nkl}$. Since all scalar
resonances remain in the lower half-plane, we can use the
first branch of \eqref{eq:Iresidue}. Integrating back with
respect to $x$, we obtain, up to an $x$-independent
integration constant,
\begin{equation}
    \log Z_{kl}^{(N)}
    =-\frac12\sum_{a=u,v}\sum_{n=0}^N
    \log(x+i\lambda^a_{nkl})
    -\frac{\pi C_N}{2}x~.
\end{equation}

At finite $N$, the mode-independent term vanishes upon
performing the zeta-regularized Matsubara sum,
\begin{equation}
\label{eq:ModeIndependentCancellation}
    C_N\sum_{k\in\mathbb Z}1
    =C_N[1+2\zeta(0)]=0~.
\end{equation}
We can therefore discard this term before removing the
overtone cutoff. Fixing the integration constant according
to the determinant normalization, we obtain, up to local
renormalization terms,\footnote{The DHS formula for a complex
scalar can be written schematically as
$Z=e^{P(\Delta)}\prod_{\rm QNM}(\omega+i\omega_{\rm QNM})^{-1}$.
Throughout this work, we suppress factors such as $e^{P(\Delta)}$
associated with local renormalization terms
\cite{Denef:2009kn,Castro:2017mfj}, as we are interested in the
spectral contribution to the one-loop partition function rather
than in the renormalization of the classical action.}
\begin{equation}
\label{eq:scalarResonanceProduct}
    Z=\prod_{k,l\in\mathbb Z}\prod_{n\geq0}
    \prod_{a=u,v}
    \frac{1}{\sqrt{x+i\lambda^a_{nkl}}}~.
\end{equation}
Using the dictionary \eqref{eq:QNMdict}, we can express
this product in terms of the quasinormal frequencies,
\begin{equation}
    Z=\prod_{k,l\in\mathbb Z}\prod_{n\geq0}
    \frac{1}{
    \sqrt{
    (\omega_{|k|,l}+iz^R_{nl})
    (\omega_{|k|,l}+iz^L_{nl})
    }}~,
\end{equation}
where we have relabeled the angular momentum for negative
$k$ and absorbed the factors of $2\pi T_{L,R}$ into the
regularized normalization. This reproduces the DHS formula
for a real scalar \cite{Kapec:2024zdj,Castro:2017mfj}.

To recover the scalar one-loop partition function in its
usual form, we evaluate the product over the angular
momentum in \eqref{eq:scalarResonanceProduct} using the
regularized identity \cite{Castro:2017mfj,Kapec:2024zdj}
\begin{equation}
\label{eq:RegularizedAngularProduct}
    \prod_{l\in\mathbb Z}
    \left(c-\frac{il}{r_+}\right)
    \propto 2\sinh(\pi r_+c)~.
\end{equation}
Writing $2\sinh y=e^y(1-e^{-2y})$ and suppressing the
exponential normalization factors, we obtain
\begin{align}
    \prod_{l\in\mathbb Z}(x+2n+1+u_{kl})
    &\propto
    1-q_L^{h+n+|k|}q_R^{h+n}~,\\
    \prod_{l\in\mathbb Z}(x+2n+1+v_{kl})
    &\propto
    1-q_L^{h+n}q_R^{h+n+|k|}~,
\end{align}
where $h=\Delta/2$ and we have used the relations
\begin{equation}
\label{eq:ChiralTemperatureRelations}
    2\pi r_+(1\mp\Omega_H)=4\pi^2T_{L,R}~,
    \qquad
    2\pi r_+=2\pi^2(T_L+T_R)~.
\end{equation}
The $u$ and $v$ families therefore cover $n_L\geq n_R$
and $n_R\geq n_L$, respectively, with
$n=\min(n_L,n_R)$ and $|k|=|n_L-n_R|$.
Away from the diagonal, the two signs of $k$ combine
two factors with exponent $-1/2$ into a single factor
with exponent $-1$. On the diagonal, $k=0$, the same
multiplicity arises from the two families. We thus
recover the familiar one-loop partition function of a
real scalar \cite{Giombi:2008vd, David:2009xg},
\begin{equation}
    Z=\prod_{n_L,n_R\geq0}
    \frac{1}{1-q_L^{h+n_L}q_R^{h+n_R}}~.
\end{equation}

We have thus recovered the scalar DHS formula directly from
the poles of the spectral measure using the integral derived
in Section~\ref{sec:toyModel}. Since all scalar resonances
remain in the lower half of the complex $\lambda$-plane,
the partition function is entirely reproduced by the
continuous spectrum. We now examine how this spectral
description is modified by the polarization structure of
spinning fields.

\section{Graviton fluctuations}
\label{sec:graviton}

In this section, we investigate the scattering poles associated with the polarization structure of the graviton. We first review the construction of the spectral measure for spinning fields and establish the restrictions on the Matsubara numbers associated with the polarization poles. We then compare the positions of the Schwarzian and rotational poles, including their non-axisymmetric partners, on the real and complex Euclidean sections and follow their motion as extremality is approached. In particular, we distinguish the crossing of a pole into the upper half-plane, which signals the possible emergence of a bound state, from its approach to a zero of the kinetic spectral function.

\subsection{Spin-2 spectral measure}
\label{sec:spin-2 spectral}

We first review the construction of the spin-$s$ spectral measure
developed in \cite{Kapec:2024zdj}, expressing it in terms of the scalar
Jost function introduced in the previous section. This representation
will allow us to track the motion of the polarization poles on the
complex Euclidean BTZ geometry.

For a spin-$s$ field $\phi_{\mu_1,\ldots,\mu_s}$ with conformal
dimension $\Delta$, the Fierz--Pauli kinetic operator on
transverse-traceless (TT) fields is \cite{Fierz:1939ix, Datta:2011za}
\begin{equation}
    \mathcal O=-\nabla^2+\Delta(\Delta-2)-s~,
\end{equation}
where $\Delta=s$ corresponds to a massless spin-$s$ gauge field.
The TT conditions are
\begin{equation}
\label{eq:TTConditions}
    \nabla^\nu\phi_{\nu\mu_2,\ldots,\mu_s}=0~,
    \qquad
    \phi^\nu{}_{\nu\mu_3,\ldots,\mu_s}=0~.
\end{equation}
We define the first-order operator $D$ by \cite{Tyutin:1997yn, Datta:2011za}
\begin{equation}
    (D\phi)_{\mu_1,\ldots,\mu_s}
    =\epsilon_{\mu_1}{}^{\alpha\beta}
    \nabla_\alpha\phi_{\beta\mu_2,\ldots,\mu_s}~,
\end{equation}
where the Euclidean epsilon tensor is normalized as
$\epsilon_{\mu\alpha\beta}\epsilon^{\nu\alpha\beta}
=2\delta_\mu^\nu$, and its orientation is chosen consistently with
the polarization conventions of \cite{Kapec:2024zdj}.
The two polarizations are described by the first-order equations
\begin{equation}
\label{eq:FirstOrderTensorEquation}
    (D\phi)_{\mu_1,\ldots,\mu_s}
    =\pm\lambda\phi_{\mu_1,\ldots,\mu_s}~.
\end{equation}
On a locally AdS$_3$ background, $D^2=-\nabla^2-(s+1)$ on TT
fields \cite{Datta:2011za}. The kinetic operator can therefore be written as
\begin{equation}
\label{eq:SpinKineticOperator}
    \mathcal O=D^2+x^2~,
    \qquad x^2=(\Delta-1)^2~.
\end{equation}
The eigenvalues of $\mathcal O$ are again $\lambda^2+x^2$, as in the
scalar case. Unlike the scalar case, however, the two signs in the
first-order equation describe distinct polarizations with the same
kinetic eigenvalue. We can account for both polarizations by absorbing
the sign into the spectral parameter $\lambda$, so that the first-order
equation becomes $D\phi=\lambda\phi$. The continuum is then parametrized
by $\lambda\in\mathbb R$, with threshold at $\lambda=0$, corresponding
to the kinetic eigenvalue $x^2$.

We now use the light-cone coordinates $w,\bar w$ introduced in
\eqref{eq:lightcone}. Let $\phi_{[p]}$ denote the component with $p$
indices along $w$ and $s-p$ along $\bar w$. The radial equations for
these components take the form of the scalar radial equation with
the shifted spectral parameter $\lambda\longmapsto\lambda-i(2p-s)$. Their relative polarization coefficients $N_p$ are fixed by the
first-order tensor equation. We can therefore use the scalar solution
obtained in the previous section to write the solution regular at
$\xi=0$ as \cite{Datta:2011za,Kapec:2024zdj}
{\small
\begin{equation}
\label{eq:masterprofile}
    \phi_{[p]}(\xi)
    =N_p\tanh^{|k|}\xi\,
    \operatorname{sech}^{1+i\lambda+2p-s}\xi\;
    {}_2F_1\!\left(
    \frac{1+i\lambda+u+2p-s}{2},
    \frac{1+i\lambda+v+2p-s}{2};
    1+|k|;\tanh^2\xi\right)~.
\end{equation}
}
Applying the same shift to the asymptotic expansion of the scalar
solution, we obtain
\begin{equation}
    \phi_{[p]}\sim N_p\Big[
    \mathcal F\big(\lambda-i(2p-s)\big)
      e^{(s-1-2p)\xi}e^{-i\lambda\xi}
    +\mathcal F\big(-\lambda+i(2p-s)\big)
      e^{(2p-s-1)\xi}e^{i\lambda\xi}\Big]~.
\end{equation}
Here, $\mathcal F$ is the scalar Jost function introduced in the
previous section, and $N_p$ is the polarization coefficient of
$\phi_{[p]}$ relative to $\phi_{[0]}$, with $N_0=1$.

Comparing the exponential behavior of the different components at
large $\xi$, we see that the leading incoming wave is carried by
$p=0$, while the leading outgoing wave is carried by $p=s$,
\begin{align}
    \phi_{[0]}^{\rm in}
    \sim \mathcal F(\lambda+is)
    e^{(s-1)\xi}e^{-i\lambda\xi}~,\quad
    \phi_{[s]}^{\rm out}
    \sim N_s(\lambda)\mathcal F(-\lambda+is)
    e^{(s-1)\xi}e^{i\lambda\xi}~.
\end{align}
Taking the ratio of their amplitudes, we obtain the S-matrix
\cite{Kapec:2024zdj},
\begin{equation}
    S_s(\lambda)=N_s(\lambda)
    \frac{\mathcal F(-\lambda+is)}{\mathcal F(\lambda+is)}~.
\end{equation}
The scalar Jost function is shifted by the spin $s$, while the
intrinsic polarization structure of the spinning field is encoded
in the factor $N_s(\lambda)$. As in the scalar calculation, we
subtract the Rindler contribution by replacing $\mathcal F$ with
$\mathcal F^{\rm BTZ}$ in this ratio. The spin-$s$ spectral measure
can therefore be decomposed into two contributions,
\begin{equation}
\label{eq:SpinSpectralMeasure}
    \mu^{(s)}_{kl}(\lambda)
    =
    \frac{1}{2\pi i}\,\partial_\lambda
    \log\!\left[
    \frac{\mathcal F^{\rm BTZ}(-\lambda+is)}
         {\mathcal F^{\rm BTZ}(\lambda+is)}
    \right]
    +
    \frac{1}{2\pi i}\,\partial_\lambda
    \log N_s(\lambda) ~.
\end{equation}
The first contribution inherits the analytic structure of the scalar
scattering problem, up to a spin-dependent shift, while the second
introduces new possible pole locations associated with the
polarizations of the spinning field. Unlike the scalar scattering
poles, these polarization poles originate from singularities in the
relative polarization coefficients rather than from zeros of the
incoming Jost function. This observation will allow us to construct
the corresponding tensor profiles directly from the residues of the
solution \eqref{eq:masterprofile} in Section~\ref{sec:profile}.

For the gravitational one-loop calculation, we will need the
polarization factors of both the graviton and the transverse vector
ghost. These are given by \cite{Kapec:2024zdj}
\begin{align}
    N_1(\lambda)&=-\frac{i\lambda+v}{i\lambda-u}~,
    \label{eq:PolarizationFactors}\\
    N_2(\lambda)&=
    \frac{(i\lambda+v-1)(i\lambda+v+1)}
         {(i\lambda-u-1)(i\lambda-u+1)}~.
    \label{eq:PolarizationFactorTwo}
\end{align}
With our definitions of $u$ and $v$, these expressions extend to
negative $k$ by the symmetry
$(T_E,\Phi)\mapsto(-T_E,-\Phi)$, which sends $(k,l)\mapsto(-k,-l)$
and leaves $u$ and $v$ unchanged for $k\ne0$. For $k=0$, we retain
the prescription $\epsilon_0=1$ introduced in the scalar calculation.
The general formula for $N_s$ can be found in \cite{Kapec:2024zdj}.

Let us first consider the resonance poles associated with the shifted
scalar contribution. The zeros of the denominator BTZ Jost function
$\mathcal F^{\rm BTZ}(\lambda+is)$ give the shifted pole families
\begin{equation}
\label{eq:ShiftedScalarPoles}
    \lambda^a_{nkl}=-i(a_{kl}+2n+1+s)~,
    \qquad a\in\{u,v\}~, \qquad n\geq0~.
\end{equation}
Recall from the scalar analysis that
$\operatorname{Re}u,\operatorname{Re}v\geq0$ throughout the physical
temperature range. Consequently, these poles satisfy 
\begin{equation}
\label{eq:ShiftedScalarPoleBound}
    \operatorname{Im}\lambda^a_{nkl}
    =-\operatorname{Re}a_{kl}-2n-1-s
    \leq-1-s~.
\end{equation}
Like the scalar resonances, they remain in the lower half of the
spectral plane and therefore undergo no Levinson transition.
New possibilities come from the polarization contribution.
Before following its poles, we need to account for cancellations
between the numerator and denominator of the polarization factor.

\paragraph{Cancellation rules.}
Some poles of $N_s(\lambda)$ are cancelled by zeros of its numerator
because $u+v=2|k|$. For $s=1$ and $s=2$, the rules are as follows.

\begin{itemize}
    \item For $s=1$, the pole at $i\lambda=u$ is absent at $k=0$.
    In this case $v=-u$ and $N_1=-1$.

    \item For $s=2$, both poles at $i\lambda=u\pm1$ are absent
    at $k=0$, where $v=-u$ and $N_2=1$. At $|k|=1$, only the
    pole at $i\lambda=u+1$ survives. In this case $v=2-u$, and
    the factor $i\lambda-u+1$ cancels between numerator and
    denominator, leaving
    \begin{equation}
        N_2(\lambda)=\frac{i\lambda-u+3}{i\lambda-u-1}~.
    \end{equation}
    For $|k|\geq2$, both polarization poles survive.
\end{itemize}

To make contact with the quasinormal-mode spectrum, recall that
the positions of the shifted scalar poles in
\eqref{eq:ShiftedScalarPoles} can be rewritten as
\begin{equation}
    i\lambda^a_{nkl}=a_{kl}+2n+1-s~,
    \qquad a\in\{u,v\}~, \qquad n\geq s~,
\end{equation}
where we have relabeled the overtone number. Using the same
labeling, we can express the positions of the polarization
poles and zeros for $s=1,2$ as
\begin{align}
    i\lambda=u+2n+1-s~,\quad
    i\lambda=-(v+2n+1-s)~,
\end{align}
where $0\leq n<s$. Notice, however, that unlike in the shifted
scalar contribution, the poles and zeros of the polarization
factor are not generally related by reflection: $u$ determines
the poles, while $v$ determines the zeros. Consequently, the
polarization contribution to the spectral measure is not
generally even in $\lambda$.

The cancellation rules described above can be summarized as
\begin{equation}
\label{eq:PolarizationCancellationRules}
    |k|\geq s-n~, \qquad 0\leq n<s~,
    \qquad s=1,2~.
\end{equation}
This condition applies to both the poles and the zeros of
the polarization factor.

Denoting the positions of the surviving poles and reflected
zeros by
\begin{align}
    i\lambda^u_{nkls}=u+2n+1-s~,\quad
    i\lambda^v_{nkls}=v+2n+1-s~,
\end{align}
we can use the dictionary
\begin{equation}
\label{eq:QNMdictS}
    x+i\lambda^u_{nkls}
    =\frac{\omega_{|k|,\epsilon_k l}+iz^R_{n,\epsilon_k l,s}}
           {2\pi T_R}~,
    \qquad
    x+i\lambda^v_{nkls}
    =\frac{\omega_{|k|,\epsilon_k l}+iz^L_{n,\epsilon_k l,s}}
           {2\pi T_L}~,
\end{equation}
to recover the quasinormal-mode frequencies
\begin{equation}
    z^R_{nl,s}=-l-2\pi iT_R(2n+\Delta-s)~,
    \qquad
    z^L_{nl,s}=l-2\pi iT_L(2n+\Delta-s)~.
\end{equation}
Thus, the polarization contribution determines which low-lying
overtones of the quasinormal-mode branches with conformal
dimension shifted by $-s$ enter the quasinormal-mode representation
of the determinant. The cancellations in the polarization factor
translate into restrictions on the Matsubara numbers associated
with these overtones.

In the quasinormal-mode approach, these exclusions follow from
the regularity conditions imposed on the Euclidean continuation
of the mode profiles at the horizon. For spin two, certain
combinations of low overtones and Matsubara numbers lead to
non-integrable behavior and must therefore be excluded
\cite{Castro:2017mfj,Datta:2011za, Keeler:2018lza, Keeler:2019wsx, Grewal:2022hlo, Kapec:2024zdj}.
In the spectral measure, the same exclusions arise directly
from cancellations between the poles and zeros of the
polarization factor $N_s(\lambda)$. We can now look for bound
states among the polarization poles that survive.

\subsection{Schwarzian and rotational poles in complex BTZ}
\label{sec:poles}

Having established the cancellation rules for the polarization poles,
we now specialize to the massless spin-2 field, for which $\Delta=2$
and $x=1$. The surviving poles of the polarization factor $N_2$
fall into two families, which we denote by $P_S$ and $P_R$,
\begin{align}
\label{eq:SpinTwoPoles}
    P_S:\quad &\lambda_S=-i(u_{kl}-1)~,\qquad |k|\geq2~,\\
    P_R:\quad &\lambda_R=-i(u_{kl}+1)~,\qquad |k|\geq1~.\label{eq:RotationalPole}
\end{align}

\paragraph{Motion of the polarization poles.}
Recall that on the real Euclidean section, which has the topology
of a solid torus, we set $\Omega_H=i\sigma$, so that $r_-$ is
imaginary. In this case,
\begin{equation}
    u_{kl}=|k|-i\left(|k|\sigma+\frac{\epsilon_k l}{r_+}\right)~,
\end{equation}
and the pole positions in \eqref{eq:SpinTwoPoles}, \eqref{eq:RotationalPole} satisfy
\begin{align}
    \operatorname{Im}\lambda_S&=1-|k|\leq-1~,\\
    \operatorname{Im}\lambda_R&=-1-|k|\leq-2~,\\
    \operatorname{Re}\lambda_{S,R}
    &=-|k|\sigma-\frac{\epsilon_k l}{r_+}~.
\end{align}
Both polarization families lie in the lower half-plane and
neither gives rise to bound states on the real Euclidean section,
consistently with the continuous spectrum discussed in
\cite{Kapec:2024zdj}.

To approach extremality, however, we keep $r_-$ real and work on
the complex Euclidean section. It is convenient to write
\begin{equation}
\label{eq:ComplexChiralMomentum}
    u_{kl}=m-i\frac{\epsilon_k l}{r_+}~,
    \qquad
    m=|k|(1-\Omega_H)=|k|\frac{T}{T_R}~,
\end{equation}
where the parameter $m$ is introduced to make contact with the
literature \cite{Acito:2025hka, Despontin:2026xzg}. The important difference between the two Euclidean
sections is that the real part of $u$ is fixed by the Matsubara
number on the real section, whereas it becomes temperature
dependent on the complex section. In particular, it approaches
zero in the near-extremal limit at fixed $k$ and finite nonzero
$T_R$.

The pole positions on the complex Euclidean section are then
\begin{align}
    \operatorname{Im}\lambda_S&=1-m~,\\
    \operatorname{Im}\lambda_R&=-1-m\leq-1~,\\
    \operatorname{Re}\lambda_{S,R}&=-\frac{\epsilon_k l}{r_+}~.
\end{align}
While the $P_R$ poles remain in the lower half-plane throughout
the physical temperature range, the $P_S$ poles cross the real
axis at $m=1$ and enter the upper half-plane when $m<1$.
Combining this condition with the restrictions on the Matsubara
numbers in \eqref{eq:SpinTwoPoles}, we find that the Schwarzian
poles lie in the upper half-plane for
\begin{equation}
\label{eq:CandidateBoundStateRange}
    2\leq |k|<\frac{T_R}{T}~.
\end{equation}
In ordinary scattering theory, such a crossing signals the
transition from a scattering resonance to a bound state.
On the complex Euclidean section, however, the radial operator
is no longer generically self-adjoint. As in the complex Robin
model of Section~\ref{sec:toyModel}, we continue the radial
operator while retaining its original radial Hilbert space.
To establish whether these poles represent bound states, we
must therefore examine the square-integrability of the
corresponding tensor profiles with respect to the inherited
radial norm. For now, we regard the $P_S$ poles in the above
range as candidate bound-state poles, whose spectral
interpretation will be established in
Section~\ref{sec:normalizability}.

\paragraph{Nearly gapless modes.}
To understand the relevance of these two polarization families
at low temperatures, recall that the kinetic spectral function
for the massless spin-2 field is $E(\lambda)=\lambda^2+1$.
Evaluating it at the poles in \eqref{eq:SpinTwoPoles}, \eqref{eq:RotationalPole} we obtain
\begin{align}
\label{eq:SchwarzianKineticValue} 
    E_S&=\lambda_S^2+1=u(2-u)~,\\ \label{eq:RotationalKineticValue}
    E_R&=\lambda_R^2+1=-u(2+u)~.
\end{align}
These expressions represent the kinetic spectral values
associated with the pole solutions, rather than necessarily
eigenvalues of the discrete spectrum.

In the axisymmetric sector, $l=0$, they reduce to
\begin{equation}
    E_S=m(2-m)~,
    \qquad
    E_R=-m(2+m)~.
\end{equation}
At fixed $k$ and finite nonzero $T_R$, their leading behavior
at low temperatures is
\begin{align}
    E_S&=2|k|\frac{T}{T_R}
    +\mathcal{O}\left(\frac{T^2}{T_R^2}\right)~,\\
    E_R&=-2|k|\frac{T}{T_R}
    +\mathcal{O}\left(\frac{T^2}{T_R^2}\right)~.
\end{align}
The vanishing of these spectral values has a simple interpretation
in the spectral plane. The kinetic spectral function has two
zeros, at $\lambda=\pm i$, and the two polarization poles
approach precisely these points in the extremal limit,
\begin{equation}
    \lambda_S\xrightarrow{T\to0}+i~,
    \qquad
    \lambda_R\xrightarrow{T\to0}-i~.
\end{equation}
It is in this sense that we refer to the solutions associated
with these poles as \emph{nearly gapless modes}: their kinetic
spectral values approach zero as the temperature is lowered,
irrespective of whether the corresponding solutions belong to
the discrete spectrum of the radial operator.

Despite their common nearly gapless character, the two families
have different spectral interpretations. The $P_S$ pole
approaches $\lambda=+i$ after crossing the real axis at $m=1$,
thus exhibiting, at the level of pole motion, the same Levinson
transition encountered in the toy model of
Section~\ref{sec:toyModel}. Whether this transition indeed
corresponds to the emergence of a normalizable bound state in
complex BTZ will be established below. In contrast, the $P_R$
pole approaches $\lambda=-i$ without undergoing a Levinson
transition, remaining a scattering resonance throughout the
physical temperature range. In particular, the vanishing
of $E_R$ does not imply the emergence of a discrete eigenvalue
approaching zero.

To make contact with previous analyses of gravitational
fluctuations around BTZ, recall that the kinetic operator
employed in \cite{Despontin:2026xzg}, in the Einstein gravity
limit, differs from ours by an overall normalization factor
of $1/(64\pi)$. With this normalization, the axisymmetric
kinetic spectral values in \eqref{eq:SchwarzianKineticValue}, \eqref{eq:RotationalKineticValue}
reproduce the exact finite-temperature results obtained
therein. In particular, using $T_R=r_0/\pi$ at extremality,
we find
\begin{align}
    \frac{E_S}{64\pi}
    &=
    \frac{|k|T}{32r_0}
    +\mathcal O(T^2)~,\\
    \frac{E_R}{64\pi}
    &=
    -\frac{|k|T}{32r_0}
    +\mathcal O(T^2)~.
\end{align}
The first expression reproduces the perturbative lifting
of the Schwarzian zero modes discussed in Section~\ref{sec:BTZ},
while the second reproduces the corresponding kinetic
spectral value obtained for the rotational modes in the
full BTZ geometry. This motivates the identification of the
axisymmetric members of the $P_S$ and $P_R$ families with
the Schwarzian and rotational modes, respectively
\cite{Kolanowski:2024zrq, Acito:2025hka, Bac:2026eqj, Despontin:2026xzg}.
We will confirm this identification at the level of their
tensor profiles in Section~\ref{sec:profile}.

\paragraph{Non-axisymmetric modes.}
The polarization poles in \eqref{eq:SpinTwoPoles}, \eqref{eq:RotationalPole} also contain
an entire family of non-axisymmetric solutions labelled by
the angular mode number $l$. For $l\neq0$, the poles acquire
a nonzero real part, and their kinetic spectral values become
\begin{align}
    E_S&=m(2-m)+\frac{l^2}{r_+^2}
    -2i(1-m)\frac{\epsilon_k l}{r_+}~,\\
    E_R&=-m(2+m)+\frac{l^2}{r_+^2}
    +2i(1+m)\frac{\epsilon_k l}{r_+}~.
\end{align}
Unlike their axisymmetric counterparts, these spectral values
are generically complex, reflecting the non-self-adjoint nature
of the radial problem on the complex Euclidean section.
The modes with $l$ and $-l$ at fixed $k$ have complex-conjugate
spectral values.

Notice that the condition for the $P_S$ poles to enter the
upper half-plane is still $m<1$, independently of the angular
mode number $l$. Nevertheless, the crossing of a polarization
pole into the upper half-plane does not necessarily imply
the emergence of a nearly gapless mode. Indeed, denoting
the finite nonzero extremal value of $r_+$ by $r_0$, we find
\begin{align}
    E_S&\xrightarrow{T\to0}
    \frac{l^2}{r_0^2}-2i\frac{\epsilon_k l}{r_0}~,\\
    E_R&\xrightarrow{T\to0}
    \frac{l^2}{r_0^2}+2i\frac{\epsilon_k l}{r_0}~.
\end{align}
Thus, at fixed nonzero extremal radius, only the axisymmetric
members of the two polarization families become nearly gapless.
We interpret the members with $l\neq0$ as the Kaluza--Klein
(KK) completion of the Schwarzian and rotational modes.

The scattering problem therefore allows us to distinguish
two properties of the polarization poles: their crossing into
the upper half-plane, which occurs only for the $P_S$ family
when $m<1$ and signals a Levinson transition at the level
of pole motion, and their approach to a zero of the kinetic
spectral function, which occurs for the axisymmetric members
of both families in the extremal limit and gives rise to
nearly gapless modes. As illustrated by the toy model
discussed in Section~\ref{sec:toyModel}, these are distinct
phenomena. The crossing of a scattering pole into the upper
half-plane is neither necessary nor sufficient for the
emergence of nearly gapless behavior.

It remains to understand how these two phenomena manifest
themselves in the one-loop partition function and, in
particular, whether the nearly gapless behavior of the two
polarization families gives rise to the same kind of
non-analytic contribution in the extremal limit. Before
addressing this question, however, we must establish the
precise spectral interpretation of the pole solutions by
constructing their tensor profiles and examining their
normalizability with respect to the inherited radial norm.

\section{Normalizability in complex BTZ}
\label{sec:normalizability}

In this section, we construct the metric perturbations
associated with the polarization poles identified in
Section~\ref{sec:poles}. In examining their normalizability,
we distinguish between square-integrability with respect
to the radial norm inherited from the real Euclidean
section and convergence of the ultralocal pairing employed
in previous analyses. We then examine the relation between
the spectral problem formulated in the full BTZ geometry
and the one formulated directly in the extremal throat.

\subsection{Schwarzian and rotational profiles}
\label{sec:profile}

Having identified the Schwarzian and rotational poles in
\eqref{eq:SpinTwoPoles} and \eqref{eq:RotationalPole},
we now construct their associated metric perturbations by
extracting the residues of the profiles \eqref{eq:masterprofile}
at the corresponding polarization poles.

Recall from Section~\ref{sec:spin-2 spectral} that the relative polarization
coefficients of a spin-2 field are $N_p$, with $p=0,1,2$.
While $N_0=1$ and $N_2$ is given by
\eqref{eq:PolarizationFactorTwo}, the polarization coefficient
associated with the mixed component $h_{w\bar w}$ is given
by \cite{Kapec:2024zdj}
\begin{equation}
\label{eq:SpinTwoMixedPolarization}
    N_1(\lambda)\big|_{s=2}
    =-\frac{i\lambda+v-1}{i\lambda-u-1}~.
\end{equation}

Let us first consider the Schwarzian pole, $i\lambda_S=u-1$.
Comparing \eqref{eq:PolarizationFactorTwo} and
\eqref{eq:SpinTwoMixedPolarization}, we see that only the
polarization coefficient $N_2$ has a pole. Thus, multiplying
the profile \eqref{eq:masterprofile} by $i\lambda-u+1$ and
taking the limit to the pole, we are left with the component
$h_{ww}$. Using the hypergeometric identity
\begin{equation}
\label{eq:HypergeometricReduction}
    {}_2F_1(a,b;b;z)=(1-z)^{-a}~,
\end{equation}
we obtain, up to an overall normalization,
\begin{align}
\label{eq:SchwarzianTangentialProfile}
    h_{ww}^{(S)}(\xi)
    &=\tanh^{|k|}\xi\,\operatorname{sech}^{u+2}\xi\,
    {}_2F_1\!\left(u+1,|k|+1;|k|+1;\tanh^2\xi\right)
    \notag\\
    &=\tanh^{|k|}\xi\,\cosh^u\xi~,
\end{align}
while $h_{w\bar w}^{(S)}=h_{\bar w\bar w}^{(S)}=0$.
Here and below, we omit the common Fourier factor
\eqref{eq:BTZFourierModes}.

For the rotational pole, $i\lambda_R=u+1$, we see from
\eqref{eq:PolarizationFactorTwo} and
\eqref{eq:SpinTwoMixedPolarization} that both $N_1$ and $N_2$
have a pole. Unlike the Schwarzian case, we therefore need
to consider two components of the metric perturbation, namely
$h_{w\bar w}$ and $h_{ww}$. Moreover, using $u+v=2|k|$,
which follows from \eqref{eq:ChiralMomentumU} and
\eqref{eq:ChiralMomentumV}, we find that the ratio of their
polarization coefficients at the pole is
\begin{equation*}
    \lim_{\lambda\to\lambda_R}\frac{N_2}{N_1}
    =-(|k|+1)~.
\end{equation*}
Multiplying \eqref{eq:masterprofile} by $i\lambda-u-1$
and taking the limit to the pole, we find that the radial
dependence of $h_{w\bar w}$ is precisely the one obtained
in \eqref{eq:SchwarzianTangentialProfile} for the Schwarzian
mode. For the component $h_{ww}$, we instead use Euler's
transformation of the hypergeometric function. Taking into
account the relative polarization coefficients, we obtain
\begin{equation}
\label{eq:RotationalTangentialProfile}
\begin{aligned}
    h_{ww}^{(R)}(\xi)
    &=\tanh^{|k|}\xi\,\cosh^u\xi
    \Big[|k|+1+(u+2)\sinh^2\xi\Big]~,\\
    h_{w\bar w}^{(R)}(\xi)
    &=-\tanh^{|k|}\xi\,\cosh^u\xi~,\\
    h_{\bar w\bar w}^{(R)}(\xi)&=0~.
\end{aligned}
\end{equation}
Notice from \eqref{eq:SchwarzianTangentialProfile} and
\eqref{eq:RotationalTangentialProfile} that both profiles
share the radial factor
\begin{equation}
\label{eq:CommonRadialFactor}
    F(\xi)=\tanh^{|k|}\xi\,\cosh^u\xi~.
\end{equation}

This factor also appears in the remaining components of the
metric perturbations, which we can obtain from the traceless
condition in \eqref{eq:TTConditions} and the first-order
tensor equation \eqref{eq:FirstOrderTensorEquation}. It is
convenient to introduce the one-forms
\begin{equation}
\label{eq:PolarizationOneForms}
\begin{aligned}
    K&=dw+\frac{2i\epsilon_k}{\sinh 2\xi}\,d\xi~,\\
    L&=\Big[|k|-1+(u-2)\sinh^2\xi\Big]K
    +2\Big(\cosh 2\xi\,dw-d\bar w\Big)~,
\end{aligned}
\end{equation}
in terms of which we can express the complete tensor profiles
as
\begin{align}
\label{eq:SchwarzianRadialComponents}
    h_{\mu\nu}^{(S)}&=F(\xi)K_\mu K_\nu~,\\
\label{eq:RotationalRadialComponents}
    h_{\mu\nu}^{(R)}&=F(\xi)K_{(\mu}L_{\nu)}~.
\end{align}
Thus, both profiles share not only the radial factor $F(\xi)$
but also the null one-form $K$, with
$K^\mu K_\mu=K^\mu L_\mu=0$.
These expressions include both the axisymmetric modes,
which become nearly gapless in the near-extremal limit,
and their KK completion discussed in Section~\ref{sec:poles}.

To make contact with the Schwarzian and rotational profiles
constructed in the literature, we use the coordinate
transformation \eqref{eq:Coord} to write the radial factor
\eqref{eq:CommonRadialFactor} in terms of the usual BTZ
radial coordinate,
\begin{equation}
\label{eq:CommonRadialFactorBTZ}
    F(\xi(r))=
    \frac{
        (r^2-r_+^2)^{|k|/2}
        (r^2-r_-^2)^{(u-|k|)/2}
    }{
        (r_+^2-r_-^2)^{u/2}
    }~.
\end{equation}
Recall from \eqref{eq:ComplexChiralMomentum} that for
the axisymmetric modes we have $u=m=|k|(1-\Omega_H)$.
In this case, up to an overall normalization, the radial
factor becomes
\begin{equation}
\label{eq:AxisymmetricRadialFactor}
    F(\xi(r))\propto
    (r^2-r_+^2)^{|k|/2}
    (r^2-r_-^2)^{-|k|\Omega_H/2}~.
\end{equation}
Applying the same coordinate transformation to the one-forms
\eqref{eq:PolarizationOneForms}, we find that the Schwarzian
profile \eqref{eq:SchwarzianRadialComponents} reproduces
the one constructed in \cite{Kolanowski:2024zrq}, while
\eqref{eq:SchwarzianRadialComponents} and
\eqref{eq:RotationalRadialComponents} reproduce the
Schwarzian and rotational profiles obtained in
\cite{Acito:2025hka,Bac:2026eqj,Despontin:2026xzg},
up to overall normalizations.

Thus, the gravitational profiles previously obtained by
solving the tensor eigenvalue problem are recovered here
directly from the residues of the polarization coefficients
associated with the scattering poles.

We can now examine the different asymptotic behavior of
these profiles. Notice from
\eqref{eq:SchwarzianTangentialProfile} and
\eqref{eq:RotationalTangentialProfile} that the $h_{ww}$
component of the rotational mode contains an additional term
proportional to $\sinh^2\xi$ with respect to the Schwarzian
mode. Using the asymptotic behavior of the common radial
factor \eqref{eq:CommonRadialFactor}, together with the
coordinate transformation \eqref{eq:Coord}, we obtain
\begin{equation}
\label{eq:PolarizationFalloffs}
\begin{aligned}
    P_S:\quad &h_{ww}\sim e^{u\xi}\sim r^u~,\\
    P_R:\quad &h_{ww}\sim e^{(u+2)\xi}\sim r^{u+2}~.
\end{aligned}
\end{equation}
For the axisymmetric modes, these reduce to the $r^m$
and $r^{m+2}$ falloffs of the Schwarzian and rotational
profiles, respectively, discussed in
\cite{Acito:2025hka,Bac:2026eqj,Despontin:2026xzg}.

Comparing \eqref{eq:PolarizationFalloffs} with the
asymptotic behavior of the BTZ metric \eqref{eq:BTZmetrics},
we see that the rotational perturbations grow faster than
the background metric at any positive temperature, whereas
the Schwarzian perturbations remain subleading for $m<2$,
where $m=\operatorname{Re}u$. The latter condition is weaker than imposing the Brown–Henneaux falloff conditions. As emphasized in
\cite{Castro:2025itb,Acito:2025hka,Bac:2026eqj,Despontin:2026xzg},
this difference in the asymptotic behavior of the profiles
is important in determining whether these fluctuations
should be included in the computation of the one-loop
partition function.

Recall, however, from our discussion in Section~\ref{sec:poles} that
the Schwarzian poles cross the real axis at $m=1$, rather
than at $m=2$. If the crossing corresponds to a Levinson
transition, as in the quantum-mechanical toy model of
Section~\ref{sec:toyModel}, we expect a stronger restriction
on the Schwarzian profiles than the one obtained by simply
requiring them to be subleading relative to the background
metric. To understand the origin of this restriction, we
now examine the normalizability of the metric perturbations
\eqref{eq:SchwarzianRadialComponents} and
\eqref{eq:RotationalRadialComponents} within the radial
Hilbert space of our scattering problem.

\subsection{Normalizability at finite temperature}
\label{sec:ComplexNormalizability}

\paragraph{The radial Hilbert space.}
Recall that our construction of the spectral measure originates
from the scattering problem on the real Euclidean section,
where the natural setting for the spectral problem is the
space of square-integrable tensor fluctuations
\cite{Acosta:2020rqq,Kapec:2024zdj}.
Using the BTZ metric \eqref{eq:BTZmetrics}, we introduce
the real orthonormal coframe
\begin{equation}
\label{eq:ScatteringFrame}
    e^1=d\xi~, \qquad
    e^2=\sinh\xi\,dT_E~, \qquad
    e^3=\cosh\xi\,d\Phi~.
\end{equation}
In this coframe, the Hermitian inner product between
metric fluctuations is given by
\begin{equation}
\label{eq:ScatteringFrameNorm}
    \langle h_1,h_2\rangle_{\rm scatt}
    =\int d^3x\,\sqrt{g}\,
    \sum_{a,b}(h_1)_{ab}^*(h_2)_{ab}~.
\end{equation}

To understand how the corresponding radial norm is inherited
by the complex Euclidean section, it is convenient to introduce
the coordinates
\begin{equation}
\label{eq:PeriodicBTZCoordinates}
    \hat\tau=2\pi T\tau~, \qquad
    \varphi=\phi+i\Omega_H\tau~,
\end{equation}
which, owing to the thermal and angular identifications
discussed in Section~\ref{sec:BTZ}, both have period $2\pi$.
In terms of these coordinates, the coordinate transformation
\eqref{eq:Coord} becomes
\begin{equation}
\label{eq:PeriodicBTZTransformation}
    T_E=\hat\tau-ir_-\varphi~, \qquad
    \Phi=r_+\varphi~.
\end{equation}
Thus, the Fourier factor \eqref{eq:BTZFourierModes}
takes the form
\begin{equation}
\label{eq:PeriodicFourierFactor}
    e^{-ikT_E-ik_-\Phi}
    =e^{-ik\hat\tau+il\varphi}~.
\end{equation}
The advantage of introducing these coordinates is that we
can keep $\hat\tau$ and $\varphi$ real when continuing to
the complex Euclidean section, thereby preserving the
orthogonality of the Fourier modes. Moreover, despite the
coframe \eqref{eq:ScatteringFrame} becoming complex, the
volume measure retains the form
\begin{equation}
\label{eq:RadialVolumeMeasure}
    d^3x\,\sqrt{g}
    =r_+\sinh\xi\cosh\xi\,
    d\xi\,d\hat\tau\,d\varphi~.
\end{equation}
The integration over the periodic directions in
\eqref{eq:ScatteringFrameNorm} therefore gives a common
factor $4\pi^2r_+$. Suppressing this factor, we obtain
the radial Hermitian norm
\begin{equation}
\label{eq:RadialScatteringNorm}
    \|h\|_{\rm scatt}^2
    =\int_0^\infty d\xi\,
    \sinh\xi\cosh\xi\sum_{a,b}|h_{ab}|^2~.
\end{equation}

Recall from the scalar analysis of Section~\ref{sec:scalar}
that the continuation to the complex Euclidean section modifies
the radial differential operator without changing the radial
coordinate or the asymptotic free-wave problem.
Similarly, for the tensor fluctuations, we continue the radial
operator while retaining the radial Hilbert space defined by
\eqref{eq:RadialScatteringNorm}. Although the continued
operator is no longer generically self-adjoint, we can still
ask whether its eigenfunctions are square-integrable with
respect to this norm.

We can now examine the normalizability of the Schwarzian
and rotational profiles \eqref{eq:SchwarzianRadialComponents}
and \eqref{eq:RotationalRadialComponents}.
Recall from \eqref{eq:PolarizationFalloffs} that their leading
tangential components grow as $e^{u\xi}$ and $e^{(u+2)\xi}$,
respectively. Converting these components into frame components
using the scattering coframe \eqref{eq:ScatteringFrame}
introduces a factor $e^{-2\xi}$. Moreover, the factorized
tensor profiles show that the components involving the radial
direction are subleading. The leading frame components
therefore behave as
\begin{align}
\label{eq:SchwarzianFrameFalloff}
    P_S:\quad &h_{ab}\sim e^{(u-2)\xi}~,\\ \label{eq:RotationalFrameFalloff}
    P_R:\quad &h_{ab}\sim e^{u\xi}~.
\end{align}

To make contact with the scattering problem, it is convenient
to absorb the radial volume measure into the frame components,
as we did in the scalar calculation of Section~\ref{sec:scalar}.
Since $(\sinh\xi\cosh\xi)^{1/2}\sim e^\xi$, the leading
rescaled frame components behave as
\begin{align}
    P_S:\quad
    &\sqrt{\sinh\xi\cosh\xi}\,h_{ab}
    \sim e^{(u-1)\xi}=e^{i\lambda_S\xi}~,\\
    P_R:\quad
    &\sqrt{\sinh\xi\cosh\xi}\,h_{ab}
    \sim e^{(u+1)\xi}=e^{i\lambda_R\xi}~,
\end{align}
where we have used the positions of the Schwarzian and
rotational poles identified in Section~\ref{sec:poles}.
Thus, both tensor profiles exhibit the outgoing-wave behavior
associated with their respective scattering poles.

Using the radial norm \eqref{eq:RadialScatteringNorm}, we
can therefore express their asymptotic contributions as
\begin{equation}
\label{eq:RadialScatteringConvergence}
\begin{aligned}
    P_S:\quad
    \|h_S\|_{\rm scatt}^2
    &\sim
    \int^\infty d\xi\,e^{-2\operatorname{Im}\lambda_S\xi}
    =
    \int^\infty d\xi\,e^{2(m-1)\xi}~,\\
    P_R:\quad
    \|h_R\|_{\rm scatt}^2
    &\sim
    \int^\infty d\xi\,e^{-2\operatorname{Im}\lambda_R\xi}
    =
    \int^\infty d\xi\,e^{2(m+1)\xi}~.
\end{aligned}
\end{equation}
Since the profiles are regular at the horizon for the
allowed values of $k$, determined by the polarization
cancellation rules \eqref{eq:PolarizationCancellationRules},
their square-integrability is determined by the convergence
of these integrals.

We see that the Schwarzian and rotational profiles are
square-integrable precisely when their corresponding
scattering poles lie in the upper half-plane. In particular,
the Schwarzian profiles are square-integrable for $m<1$,
whereas the rotational profiles are never square-integrable
in the physical temperature range. Using the definition
$m=|k|T/T_R$ in \eqref{eq:ComplexChiralMomentum}, together
with the restrictions on the Matsubara numbers in
\eqref{eq:SpinTwoPoles}, we recover precisely the range
\eqref{eq:CandidateBoundStateRange} identified in Section~\ref{sec:poles}, now as a
condition for the existence of normalizable Schwarzian
bound states,
\begin{equation}
\label{eq:SchwarzianBoundStateRange}
    2\leq |k|<\frac{T_R}{T}~.
\end{equation}
The inequality is strict: at $m=1$, the Schwarzian pole
lies on the real axis and the corresponding radial norm
diverges.

We have thus established that the motion of the Schwarzian
poles discussed in Section~\ref{sec:poles} corresponds to
a Levinson transition in the sense introduced in
Section~\ref{sec:toyModel}. Here, we refer to the
square-integrable eigenfunctions of the continued radial
operator as bound states, although their kinetic eigenvalues
need not be real. In contrast, the rotational poles remain
scattering resonances even when their axisymmetric members
become nearly gapless in the near-extremal limit.

We can now understand the spectral origin of the finite, temperature dependent Schwarzian tower discussed in Section~\ref{sec:intro}. In a given Matsubara sector, the Schwarzian pole becomes a bound state only when $T<T_R/|k|$. The finite tower is therefore a direct
consequence of the Levinson transition rather than an
externally imposed cutoff on the spectrum.

We can also understand why radial square-integrability imposes a stronger restriction than simply requiring the Schwarzian perturbations to remain subleading relative to the background metric
\cite{Acito:2025hka,Bac:2026eqj,Despontin:2026xzg}.
As discussed in Section~\ref{sec:profile}, requiring
the Schwarzian perturbations to remain subleading relative
to the background metric yields the condition $m<2$,
i.e.\ $|k|<2T_R/T$. Square-integrability, however, requires
that we also account for the growth of the radial volume
measure. The connection between square-integrability and
the asymptotic boundary conditions of metric fluctuations
on real Euclidean AdS$_3$ geometries was discussed in
\cite{Acosta:2020rqq}.

For later use, it is convenient to evaluate the Schwarzian
norm explicitly. Using the factorized profile
\eqref{eq:SchwarzianRadialComponents}, together with the
one-form $K$ in \eqref{eq:PolarizationOneForms}, we obtain
\begin{equation}
    \sum_{a,b}|(h_S)_{ab}|^2
    =\frac{4|F(\xi)|^2}{\sinh^4\xi}~.
\end{equation}
Substituting this expression into
\eqref{eq:RadialScatteringNorm} and using the change of
variable $t=\sinh^2\xi$, we find
\begin{equation}
\label{eq:SchwarzianHermitianNorm}
    \|h_S\|_{\rm scatt}^2
    =2\frac{\Gamma(|k|-1)\Gamma(1-m)}
    {\Gamma(|k|-m)}~,
    \qquad |k|\geq2~, \qquad m<1~.
\end{equation}

\paragraph{Comparison with the ultralocal pairing.}
Having established which of the pole profiles belong to
the radial Hilbert space, we can now compare our results
with the normalizability conditions obtained in the literature.
In particular, the rotational modes were found to have finite
ultralocal pairings \cite{Gibbons:1978ji, Christensen:1979iy, Marolf:2022ntb, Liu:2023jvm, Kontsevich:2021dmb, Witten:2021nzp} at sufficiently low temperatures
\cite{Acito:2025hka,Bac:2026eqj,Despontin:2026xzg},
even though, according to our scattering construction,
they remain resonances.

To understand this discrepancy, recall that the normalizability
conditions in \cite{Kolanowski:2024zrq,Acito:2025hka,
Bac:2026eqj,Despontin:2026xzg} were obtained using the
ultralocal bilinear pairing
\begin{equation}
\label{eq:UltralocalPairing}
    \mathcal B(h_1,h_2)
    =\int d^3x\,\sqrt{g}\,
    g^{\mu\alpha}g^{\nu\beta}
    (h_1)_{\mu\nu}(h_2)_{\alpha\beta}~.
\end{equation}
This pairing is natural from the perspective of the
gravitational quadratic action, since it can be analytically
continued together with the metric. On the real Euclidean
section, $\mathcal B(h^*,h)$ coincides with the Hermitian
norm \eqref{eq:ScatteringFrameNorm}. On the complex
Euclidean section, however, the bilinear pairing
\eqref{eq:UltralocalPairing} does not itself define a
positive-definite norm. 
This is analogous to the situation discussed in the toy model around equation \eqref{eq:ComplexRobinBilinear}. 

In particular, owing to the Fourier dependence of the profiles
in \eqref{eq:PeriodicFourierFactor}, the ultralocal pairing
couples metric fluctuations with opposite Fourier labels
$(k,l)$ and $(-k,-l)$. From the definition of $u_{kl}$
in \eqref{eq:ChiralMomentumU}, we see that $u_{kl}$
is invariant under this transformation, whereas $\epsilon_k$
changes sign. Consequently, the two profiles are not related
by complex conjugation in the coframe
\eqref{eq:ScatteringFrame}, and the convergence of the
ultralocal pairing need not coincide with that of the
Hermitian radial norm.

We can understand the origin of the different convergence
conditions directly from the asymptotic behavior of the tensor
profiles. Recall from \eqref{eq:SchwarzianTangentialProfile}
and \eqref{eq:RotationalTangentialProfile} that the leading
tangential polarization of both families is proportional to
$dw\otimes dw$. Expressing the one-form $dw$ in the
coframe \eqref{eq:ScatteringFrame}, we obtain
\begin{equation}
\label{eq:ScatteringLightconeOneForm}
    dw=\frac{e^2}{\sinh\xi}
    +i\frac{e^3}{\cosh\xi}
    \sim 2e^{-\xi}(e^2+ie^3)~.
\end{equation}
Notice that the leading polarization $e^2+ie^3$ is null
under the bilinear metric contraction, whereas its Hermitian
contraction is nonvanishing,
\begin{equation}
\label{eq:NullPolarizationContractions}
\begin{aligned}
    (e^2+ie^3)\cdot(e^2+ie^3)
    &=1+i^2=0~,\\
    \sum_a |(e^2+ie^3)_a|^2
    &=|1|^2+|i|^2=2~.
\end{aligned}
\end{equation}
We can quantify the asymptotic suppression resulting from
this cancellation using the inverse metric components in
light-cone coordinates. Using the BTZ metric
\eqref{eq:BTZmetrics} and the light-cone coordinates
introduced in \eqref{eq:lightcone}, we find
\begin{align}
    g^{ww}=g^{\bar w\bar w}
    &=\frac{1}{\sinh^2\xi}
    -\frac{1}{\cosh^2\xi}
    \sim e^{-4\xi}~,\\
    g^{w\bar w}
    &=\frac{1}{\sinh^2\xi}
    +\frac{1}{\cosh^2\xi}
    \sim e^{-2\xi}~.
\end{align}
Thus, for a tensor polarized along $dw\otimes dw$, the
bilinear contraction involves $(g^{ww})^2$, whereas its
Hermitian contraction in the scattering coframe
\eqref{eq:ScatteringFrame} involves $(g^{w\bar w})^2$.
The former is therefore suppressed by an additional factor
$e^{-4\xi}$ with respect to the latter.

To see how this cancellation affects the convergence of the
ultralocal pairing for the complete tensor profiles, we use
the expressions \eqref{eq:SchwarzianRadialComponents} and
\eqref{eq:RotationalRadialComponents}. In particular, from
the definition of $K$ in \eqref{eq:PolarizationOneForms},
we find
\begin{equation}
    K_{(k,l)}^\mu K_\mu^{(-k,-l)}
    =\frac{8}{\sinh^2 2\xi}~.
\end{equation}
Denoting the tensor contraction between opposite Fourier
modes by
\begin{equation}
    C=g^{\mu\alpha}g^{\nu\beta}
    h_{\mu\nu}^{(k,l)}h_{\alpha\beta}^{(-k,-l)}~,
\end{equation}
we obtain, upon suppressing the common Fourier factors,
\begin{equation}
\label{eq:UltralocalContractions}
\begin{aligned}
    C_S&=\frac{64F(\xi)^2}{\sinh^4 2\xi}~,\\
    C_R&=\frac{64F(\xi)^2}{\sinh^4 2\xi}
    \left[
    \Big(|k|-1+(u-2)\sinh^2\xi\Big)^2
    -\sinh^2 2\xi
    \right]~.
\end{aligned}
\end{equation}
Using the radial volume measure in
\eqref{eq:RadialVolumeMeasure}, we find that the corresponding
integrands behave asymptotically as
\begin{align}
    \sinh\xi\cosh\xi\,C_S
    &\sim e^{2(u-3)\xi}~,\\
    \sinh\xi\cosh\xi\,C_R
    &\sim u(u-4)e^{2(u-1)\xi}~.
\end{align}
Comparing these expressions with
\eqref{eq:RadialScatteringConvergence}, we see that the
cancellation discussed above persists for the complete
tensor profiles, giving rise to a two-unit shift in the
convergence conditions for $m$. Consequently, at positive
temperature, the ultralocal pairings of the Schwarzian and
rotational modes converge for $m<3$ and $m<1$, respectively.
The exceptional cancellation of the leading rotational
contribution at $u=4$ does not restore convergence.

As in the calculation of the Schwarzian norm in
\eqref{eq:SchwarzianHermitianNorm}, the radial integrals
can be evaluated explicitly using the variable
$t=\sinh^2\xi$, for which $\sinh\xi\cosh\xi\,d\xi=dt/2$.
Suppressing the common volume factor $4\pi^2r_+$, we obtain
\begin{equation}
\label{eq:UltralocalRadialIntegrals}
\begin{aligned}
    \mathcal B_S
    &=2\frac{\Gamma(|k|-1)\Gamma(3-u)}
    {\Gamma(|k|+2-u)}~,
    \qquad |k|\geq2~, \qquad m<3~,\\
    \mathcal B_R
    &=-2(u+2)
    \frac{\Gamma(|k|)\Gamma(1-u)}
    {\Gamma(|k|+1-u)}~,
    \qquad |k|\geq1~, \qquad m<1~.
\end{aligned}
\end{equation}
Outside the indicated convergence ranges, these expressions
should be understood as meromorphic continuations of the
radial integrals.

Combining these results with the asymptotic analysis of
Section~\ref{sec:profile}, we can summarize the three
different conditions on the Schwarzian and rotational
profiles at positive temperature as follows:
\begin{equation}
\label{eq:FiniteTemperatureNormComparison}
    \begin{array}{c|cc}
     & P_S & P_R \\ \hline
    \text{Subleading relative to the background}
        & m<2 & \text{Never} \\
    \text{Finite ultralocal pairing}
        & m<3 & m<1 \\
    \text{Radial square-integrability}
        & m<1 & m<-1
    \end{array}
\end{equation}
For $l=0$, the conditions obtained from the ultralocal
pairing reproduce those reported in
\cite{Kolanowski:2024zrq,Acito:2025hka,
Bac:2026eqj,Despontin:2026xzg}.
As noted in footnote~9 of \cite{Kolanowski:2024zrq},
the ultralocal pairing of the Schwarzian modes can remain
finite even after these modes have merged with the
continuum. Our analysis explains this observation through
the cancellations associated with their null polarization
structure. The same mechanism also explains how the
rotational modes can have finite ultralocal pairings
without becoming bound states.

Thus, while the ultralocal pairing \eqref{eq:UltralocalPairing}
is natural from the perspective of the gravitational quadratic
action, its convergence is not sufficient to establish the
existence of a bound state in our radial spectral problem.
As we will see in the next subsection, this distinction is
particularly important when interpreting the Schwarzian and
rotational zero modes of the extremal throat.

\subsection{Normalizability in the extremal throat}
\label{sec:ThroatNormalizability}

In the previous subsection, we showed that the rotational modes
do not belong to the radial Hilbert space of the full BTZ
scattering problem. On the other hand, both the Schwarzian
and rotational modes appear as normalizable zero modes in
the near-horizon geometry of the extremal BTZ black hole
\cite{Acito:2025hka,Bac:2026eqj,Despontin:2026xzg}.
To understand how these two observations are consistent,
we now examine the relation between the spectral problem
formulated in the full geometry and the one formulated directly
in the extremal throat.

\paragraph{The near-horizon coframe.}
Recall that the periodic coordinates introduced in
\eqref{eq:PeriodicBTZCoordinates} are related to the adapted
coordinates $T_E,\Phi$ through
\eqref{eq:PeriodicBTZTransformation}. To obtain the near-horizon
geometry, we take the limit $r_+\to r_-=r_0$ while keeping
the radial coordinate $\xi$ in \eqref{eq:Coord} fixed.
In this limit, the coordinate transformation
\eqref{eq:PeriodicBTZTransformation} becomes
\begin{equation}
\label{eq:ExtremalCoordinateTransformation}
    dT_E=d\hat\tau-ir_0d\varphi~, \qquad
    d\Phi=r_0d\varphi~.
\end{equation}
Substituting these expressions into the BTZ metric
\eqref{eq:BTZmetrics}, we obtain \cite{Coussaert:1994tu, Balasubramanian:2003kq, Kapec:2024zdj}
\begin{equation}
\label{eq:ExtremalBTZMetric}
    ds^2=d\xi^2
    +\sinh^2\xi\,(d\hat\tau-ir_0d\varphi)^2
    +r_0^2\cosh^2\xi\,d\varphi^2~.
\end{equation}
Introducing the radial coordinate $\eta=2\xi$, we can
rewrite \eqref{eq:ExtremalBTZMetric} in the familiar form
of a $U(1)$ fiber over AdS$_2$,
\begin{equation}
\label{eq:ComplexBTZThroat}
    ds^2=
    \frac{1}{4}
    \left(d\eta^2+\sinh^2\eta\,d\hat\tau^2\right)
    +\left[
    r_0d\varphi
    -\frac{i}{2}(\cosh\eta-1)d\hat\tau
    \right]^2~,
\end{equation}
as used, for instance, in \cite{Despontin:2026xzg}.

While the metric \eqref{eq:ExtremalBTZMetric} is naturally
expressed in terms of the coframe \eqref{eq:ScatteringFrame}
inherited from the full BTZ geometry, the representation
\eqref{eq:ComplexBTZThroat} suggests the fiber-adapted
orthonormal coframe
\begin{equation}
\label{eq:NearHorizonCoframe}
    \bar e^1=\frac{1}{2}d\eta~, \qquad
    \bar e^2=\frac{1}{2}\sinh\eta\,d\hat\tau~, \qquad
    \bar e^3=r_0d\varphi
    -\frac{i}{2}(\cosh\eta-1)d\hat\tau~.
\end{equation}

Notice from \eqref{eq:ComplexBTZThroat} that although the
temporal component of the AdS$_2$ base grows as $e^{2\eta}$,
this leading growth is cancelled by the contribution from
the complex fiber. Indeed, the corresponding component of
the three-dimensional metric is given by $ g_{\hat\tau\hat\tau}=\frac{1}{2}(\cosh\eta-1)$,
which grows only as $e^\eta$.

This different asymptotic behavior is reflected in the relation
between the fiber-adapted coframe \eqref{eq:NearHorizonCoframe}
and the scattering coframe \eqref{eq:ScatteringFrame}.
Using \eqref{eq:ExtremalCoordinateTransformation}, we find
\begin{equation}
\label{eq:NearHorizonFrameTransformation}
    \begin{pmatrix}
        \bar e^2\\
        \bar e^3
    \end{pmatrix}
    =
    \begin{pmatrix}
        \cosh\xi&i\sinh\xi\\
        -i\sinh\xi&\cosh\xi
    \end{pmatrix}
    \begin{pmatrix}
        e^2\\
        e^3
    \end{pmatrix}~.
\end{equation}
Denoting this transformation matrix by $O$, we have
\begin{equation}
    O^TO=\mathbb 1~, \qquad
    O^\dagger O\neq\mathbb 1~.
\end{equation}
Thus, although the two coframes describe the same metric,
they are related by a complex orthogonal rather than a
unitary transformation. Moreover, from
\eqref{eq:NearHorizonFrameTransformation}, we see that
\begin{equation}
\label{eq:NearHorizonNullFrameTransformation}
    \bar e^2\pm i\bar e^3
    =e^{\pm\xi}(e^2\pm ie^3)~,
\end{equation}
so the transformation is not uniformly bounded at the
asymptotic end of the throat.

The significance of this observation becomes apparent when
comparing the radial norm \eqref{eq:RadialScatteringNorm}
inherited from the full BTZ geometry with the Hermitian
norm defined using the fiber-adapted coframe
\eqref{eq:NearHorizonCoframe},
\begin{equation}
\label{eq:NearHorizonHermitianNorm}
    \|h\|_{\rm NH}^2
    =\int_0^\infty d\xi\,
    \sinh\xi\cosh\xi\sum_{a,b}|\bar h_{ab}|^2~.
\end{equation}

Recall from \eqref{eq:ScatteringLightconeOneForm} that
the leading tangential polarization of the Schwarzian and
rotational profiles is encoded in the one-form $e^2+ie^3$.
Although its Hermitian contraction in the scattering coframe
is constant, as shown in \eqref{eq:NullPolarizationContractions},
using \eqref{eq:NearHorizonNullFrameTransformation} we find
that its Hermitian contraction in the fiber-adapted coframe is
\begin{equation}
    \sum_{\bar a}|(e^2+ie^3)_{\bar a}|^2
    =2e^{-2\xi}~.
\end{equation}
Consequently, for a tensor polarized along
$(e^2+ie^3)\otimes(e^2+ie^3)$, the Hermitian contraction
in the fiber-adapted coframe is suppressed by a factor
$e^{-4\xi}$ with respect to that in the scattering coframe.

We thus see that, unlike the ultralocal bilinear pairing
\eqref{eq:UltralocalPairing}, the Hermitian norm obtained
by taking the absolute squares of the frame components is
not invariant under the change of coframe
\eqref{eq:NearHorizonFrameTransformation}. Furthermore,
since this transformation is asymptotically unbounded,
the two norms \eqref{eq:RadialScatteringNorm} and
\eqref{eq:NearHorizonHermitianNorm} need not define equivalent
spaces of square-integrable fluctuations. To determine how
this affects the normalizability of the Schwarzian and
rotational zero modes, we now examine their complete
limiting tensor profiles.

\paragraph{Normalizability of the near-horizon zero modes.}
An advantage of having obtained the exact profiles of the
Schwarzian and rotational modes in Section~\ref{sec:profile}
is that we can directly take their near-horizon limit.
Let us consider the axisymmetric modes, for which $u=m\to0$
as we approach extremality at fixed $k$, following
\eqref{eq:ComplexChiralMomentum}. In this limit, the common
radial factor \eqref{eq:CommonRadialFactor} reduces to
\begin{equation}
\label{eq:NearHorizonCommonRadialFactor}
    F_0(\eta)=\tanh^{|k|}(\eta/2)~.
\end{equation}
Similarly, using the coordinate transformation
\eqref{eq:ExtremalCoordinateTransformation} and the
fiber-adapted coframe \eqref{eq:NearHorizonCoframe},
we can express the one-forms $K$ and $L$ in
\eqref{eq:PolarizationOneForms} as
\begin{equation}
\label{eq:NearHorizonOneForms}
\begin{aligned}
    K^{(0)}
    &=\frac{2i\epsilon_k}{\sinh\eta}\,L_k~,\\
    L^{(0)}
    &=(|k|-\cosh\eta)K^{(0)}
    +4i\bar e^3~,
\end{aligned}
\end{equation}
where we have introduced the one-form
\begin{equation}
\label{eq:NearHorizonLk}
    L_k=\bar e^1-i\epsilon_k\bar e^2~.
\end{equation}
Substituting \eqref{eq:NearHorizonCommonRadialFactor}
and \eqref{eq:NearHorizonOneForms} into the tensor profiles
\eqref{eq:SchwarzianRadialComponents} and
\eqref{eq:RotationalRadialComponents}, we obtain \cite{Camporesi:1994ga}
\begin{equation}
\label{eq:NearHorizonSchwarzianProfile}
    h_S^{(0)}
    =-\frac{4F_0(\eta)}{\sinh^2\eta}
    L_k\otimes L_k~,
\end{equation}
and
\begin{equation}
\label{eq:NearHorizonRotationalProfile}
    h_R^{(0)}
    =4F_0(\eta)
    \left[
    \frac{\cosh\eta-|k|}{\sinh^2\eta}
    L_k\otimes L_k
    -\frac{\epsilon_k}{\sinh\eta}
    \left(
    L_k\otimes\bar e^3+\bar e^3\otimes L_k
    \right)
    \right]~.
\end{equation}
Here, we have omitted the common Fourier factor
$e^{-ik\hat\tau}$, which follows from
\eqref{eq:PeriodicFourierFactor} upon setting $l=0$.
Up to overall normalizations and the identification of the
Matsubara labels $n=-k$, the profiles
\eqref{eq:NearHorizonSchwarzianProfile} and
\eqref{eq:NearHorizonRotationalProfile} reproduce the
near-horizon zero modes obtained in
\cite{Kolanowski:2024zrq,Acito:2025hka,Bac:2026eqj,
Despontin:2026xzg}.

From the complete limiting profiles
\eqref{eq:NearHorizonSchwarzianProfile} and
\eqref{eq:NearHorizonRotationalProfile}, we see that in
the fiber-adapted coframe the leading asymptotic behavior is
\begin{align}
    h_S^{(0)}:\quad &\bar h_{ab}\sim e^{-2\eta}~,\\
    h_R^{(0)}:\quad &\bar h_{ab}\sim e^{-\eta}~.
\end{align}
Since the radial volume measure becomes
$\sinh\xi\cosh\xi\,d\xi
    =\frac{1}{4}\sinh\eta\,d\eta~,$ both limiting profiles are square-integrable with respect
to the Hermitian norm \eqref{eq:NearHorizonHermitianNorm}
defined in the fiber-adapted coframe.

For comparison, setting $u=0$ in the asymptotic behavior
of the profiles in the scattering coframe \eqref{eq:SchwarzianFrameFalloff}, 
\eqref{eq:RotationalFrameFalloff} obtained in
Section~\ref{sec:ComplexNormalizability}, we find
\begin{align}
    h_S^{(0)}:\quad &h_{ab}\sim e^{-\eta}~,\\
    h_R^{(0)}:\quad &h_{ab}\sim 1~.
\end{align}
Consequently, the asymptotic contributions to the two
Hermitian norms behave as
\begin{equation}
    \begin{array}{c|cc}
     & h_S^{(0)} & h_R^{(0)} \\[3pt] \hline
    \text{Scattering coframe}
        & \displaystyle\int^\infty d\eta\,e^{-\eta}
        & \displaystyle\int^\infty d\eta\,e^\eta \\[7pt]
    \text{Fiber-adapted coframe}
        & \displaystyle\int^\infty d\eta\,e^{-3\eta}
        & \displaystyle\int^\infty d\eta\,e^{-\eta}
    \end{array}
\end{equation}
Thus, the unbounded transformation relating the two coframes
changes the square-integrability of the rotational zero mode,
whereas the Schwarzian zero mode is square-integrable with
respect to both Hermitian norms.

We can also compare the Hermitian norm defined in the
fiber-adapted coframe with the ultralocal pairing obtained
in the previous subsection. Notice that under
$k\mapsto-k$, the one-form $L_k$ in \eqref{eq:NearHorizonLk}
is mapped to its complex conjugate in the fiber-adapted
coframe. For the Schwarzian profile
\eqref{eq:NearHorizonSchwarzianProfile}, the components
associated with opposite Matsubara numbers are therefore
related by complex conjugation. Consequently, the ultralocal
pairing between opposite Fourier modes coincides with the
Hermitian norm $\|h_S^{(0)}\|_{\rm NH}^2$.

For the rotational profile \eqref{eq:NearHorizonRotationalProfile},
however, the second term contains an additional factor of
$\epsilon_k$, which changes sign under $k\mapsto-k$.
Thus, the components mixing the AdS$_2$ directions with
the fiber contribute with opposite signs to the ultralocal
and Hermitian contractions. The difference between the two
radial integrals is given by
\begin{align}
    \|h_R^{(0)}\|_{\rm NH}^2-\mathcal B_R^{(0)}
    &=32\int_0^\infty d\eta\,
    \frac{\tanh^{2|k|}(\eta/2)}{\sinh\eta}
    \notag\\
    &=\frac{16}{|k|}~.
\end{align}

On the other hand, the ultralocal pairings and the Schwarzian
norm in the scattering coframe follow directly from
\eqref{eq:UltralocalRadialIntegrals} and
\eqref{eq:SchwarzianHermitianNorm}, evaluated at $u=m=0$.
We can therefore summarize the three radial pairings as
\begin{equation}
\label{eq:ExtremalNormComparison}
    \begin{array}{c|cc}
     & h_S^{(0)} & h_R^{(0)} \\[3pt] \hline
    \mathcal B
    & \displaystyle\frac{4}{|k|(|k|^2-1)}
    & \displaystyle-\frac{4}{|k|}\\[10pt]
    \|\cdot\|_{\rm NH}^2
    & \displaystyle\frac{4}{|k|(|k|^2-1)}
    & \displaystyle\frac{12}{|k|}\\[10pt]
    \|\cdot\|_{\rm scatt}^2
    & \displaystyle\frac{2}{|k|-1}
    & \text{divergent}
    \end{array}
\end{equation}
where, as in the previous subsection, we have suppressed
the common Fourier volume. Recall that $|k|\geq2$ for the
Schwarzian mode and $|k|\geq1$ for the rotational mode.
The negative sign of the rotational ultralocal pairing
depends on the phase convention for the paired modes and
should not be interpreted as the sign of a positive-definite
norm.

We thus see from \eqref{eq:ExtremalNormComparison} that
although both zero modes are square-integrable with respect
to the Hermitian norm \eqref{eq:NearHorizonHermitianNorm}
defined directly in the extremal throat, only the Schwarzian
zero mode is square-integrable with respect to the radial
norm \eqref{eq:RadialScatteringNorm} inherited from the
full BTZ geometry.

This brings us back to the different spectral interpretations
of the Schwarzian and rotational poles discussed in
Section~\ref{sec:poles}. Recall from \eqref{eq:SpinTwoPoles} and
\eqref{eq:RotationalPole} that the axisymmetric poles
approach $\lambda_S=+i$ and $\lambda_R=-i$ in the extremal
limit, respectively. Using the kinetic operator
\eqref{eq:SpinKineticOperator} for the massless spin-2
field, we see that both poles approach zeros of the kinetic
spectral function $E=\lambda^2+1$. This explains why both
limiting profiles solve the zero-mode equation in the
extremal throat.

Thus, normalizability in the fiber-adapted description
of the extremal throat does not guarantee that a zero mode
originates from a discrete eigenstate of the full gravitational
kinetic operator. This distinction addresses the question
formulated in Section~\ref{sec:intro} concerning the different
behavior of the two families under near-horizon perturbation
theory. At fixed allowed Matsubara number, the Schwarzian
zero mode is the extremal limit of a normalizable eigenfunction
of the full geometry, providing the spectral foundation for
its perturbative lifting at low temperatures. In contrast,
the rotational zero mode has no such discrete spectral
origin. Treating it as an ordinary normalizable eigenfunction
and applying conventional eigenvalue perturbation theory
around it is not justified within the radial Hilbert space
of our scattering construction. This provides a spectral
explanation for the breakdown of conventional near-horizon
perturbation theory identified in \cite{Bac:2026eqj}.
It is also consistent with the resolution proposed in
\cite{Despontin:2026xzg}, where we recovered the leading
temperature correction to the rotational kinetic spectral
value of the full geometry by allowing non-normalizable
corrections to the throat zero modes and accounting for
the associated boundary flux.

\section{One-loop partition function revisited}
\label{sec:OneLoop}

In the previous sections, we identified the Schwarzian and
rotational poles in the spectral measure of the graviton and
established their different spectral interpretations. While
the Schwarzian poles undergo a Levinson transition, giving
rise to bound states at sufficiently low temperatures, the
rotational poles remain scattering resonances throughout
the physical temperature range. Recall, however, from the
toy model of Section~\ref{sec:toyModel} that a scattering
resonance can contribute to the one-loop partition function
even though it does not belong to the discrete spectrum.

In this section, we first determine which spectral contributions
survive the cancellations between the graviton and ghost sectors.
We then examine how the continuous and discrete contributions
combine across the Levinson transition and identify the spectral
origin of the logarithmic correction near extremality.

\subsection{Graviton determinant and ghost cancellation}
\label{sec:GravitonDeterminant}

The gravitational one-loop partition function is given by
the ratio of functional determinants
\cite{Gibbons:1978ji, Christensen:1979iy, Giombi:2008vd, Castro:2017mfj},
\begin{equation}
\label{eq:GravityDeterminant}
    Z_{\rm 1-loop}
    =
    \frac{
        \det_{\rm T}^{1/2}(-\nabla^2+2)
    }{
        \det_{\rm TT}^{1/2}(-\nabla^2-2)
    }~,
\end{equation}
where the numerator accounts for the transverse vector ghost
and the denominator for the transverse-traceless metric
fluctuations. Applying the spectral representation of the
spin-dependent kinetic operator in \eqref{eq:SpinKineticOperator}
to the graviton, $(s,\Delta)=(2,2)$, and the ghost,
$(s,\Delta)=(1,3)$ \cite{Kapec:2024zdj}, we obtain their
respective kinetic spectral functions,
\begin{align}
\label{eq:GravitonKineticFunction}
    \text{Graviton:}\qquad
    &E^{(2)}(\lambda)=\lambda^2+1~,\\
\label{eq:GhostKineticFunction}
    \text{Ghost:}\qquad
    &E^{(1)}(\lambda)=\lambda^2+4~.
\end{align}

Following the spectral decomposition introduced in
\eqref{eq:relativeZ} and taking into account the bound
states identified in Section~\ref{sec:ComplexNormalizability},
we write 
\begin{equation}
\label{eq:GravitySpectralDecomposition}
\log Z_{\rm 1-loop}
    =
    \log Z_{\rm cont}
    +
    \log Z_{\rm b.s.}~.
\end{equation}
Unlike in the scalar calculation \eqref{eq:scalar1-loop},
where the integration over the entire real axis was introduced
using the evenness of the spectral measure, here the positive
and negative values of $\lambda$ account for the two helicities
of the spinning field, as discussed following
\eqref{eq:SpinKineticOperator}. The continuum contribution
is therefore given by
\begin{equation}
\label{eq:GravityContinuum}
    \log Z_{\rm cont}
    =-\frac12
    \sum_{k,l\in\mathbb Z}
    \int_{\mathbb R}d\lambda\,
    \Big[
    \mu^{(2)}_{kl}(\lambda)\log(\lambda^2+1)-\mu^{(1)}_{kl}(\lambda)\log(\lambda^2+4)
    \Big]~.
\end{equation}

To evaluate \eqref{eq:GravityContinuum}, we use the
decomposition of the spin-$s$ spectral measure established
in \eqref{eq:SpinSpectralMeasure},
\begin{equation}
\label{eq:SpinMeasureDecomposition}
    \mu^{(s)}_{kl}(\lambda)
    =
    \mu_\Gamma^{(s)}(\lambda)
    +
    \mu_N^{(s)}(\lambda)~,
\end{equation}
where the first contribution originates from the shifted
scalar Jost function and the second from the polarization
factor $N_s$. Here and below, we suppress the Fourier
labels $(k,l)$ on the individual contributions.

\paragraph{Cancellation of the shifted scalar contributions.}

Using the scalar spectral measure \eqref{eq:scalarSpectralMeasure}
and the shifted resonance positions \eqref{eq:ShiftedScalarPoles},
we obtain
\begin{equation}
\label{eq:SpinGammaMeasures}
    \mu_\Gamma^{(s)}(\lambda)
    \doteq
    \frac{1}{2\pi i}
    \sum_{a=u,v}\sum_{n\geq0}
    \left[
        \frac{1}{\lambda-i(a+1+s+2n)}
        -
        \frac{1}{\lambda+i(a+1+s+2n)}
    \right]~,
\end{equation}
where $\doteq$ indicates that the mode-independent
convergence terms are treated according to the regularization
prescription of Section~\ref{sec:scalar}.

Since the corresponding scattering poles remain in the
lower half-plane, as established in \eqref{eq:ShiftedScalarPoleBound},
their contribution follows directly from the first branch of
\eqref{eq:Iresidue}. Taking into account the factor of two
relative to the scalar calculation, a scattering pole at
$\lambda=-ib$, together with its reflected zero at
$\lambda=ib$, contributes to the continuum determinant as
\begin{equation}
\label{eq:ReflectedPoleZeroContribution}
    Z_{\rm cont}^{(s)}=(x+b)^{-1}~.
\end{equation}

Using the kinetic spectral functions
\eqref{eq:GravitonKineticFunction} and
\eqref{eq:GhostKineticFunction}, we see that the combination
$x+b$ coincides for the graviton and ghost,
\begin{align}
    x^{(2)}+b^{(2)}
    &=1+(a+3+2n)\nonumber\\
    &=2+(a+2+2n)=x^{(1)}+b^{(1)}~.
\end{align}
Consequently, the shifted scalar contributions cancel pair by pair,
\begin{equation}
\label{eq:ScalarGhostCancellation}
\begin{aligned}
    \left.\log Z_{\rm cont}\right|_\Gamma
    &\doteq
    -\sum_{k,l\in\mathbb Z}
    \sum_{a=u,v}\sum_{n\geq0}
    \log\frac{1+a+3+2n}{2+a+2+2n}=0~.
\end{aligned}
\end{equation}
This cancellation can be performed at finite overtone cutoff,
with the mode-independent convergence terms removed according
to the regularization prescription established in
\eqref{eq:ModeIndependentCancellation} before removing the cutoff.

Thus, although the shifted scalar spectral measures of the
graviton and ghost differ, their contributions to the continuum
determinant cancel. We are therefore left with the polarization
contributions of the two fields.

\paragraph{Helicity decomposition of the continuum determinant.}

Using the identification of the Schwarzian and rotational
pole families in \eqref{eq:SpinTwoPoles}, \eqref{eq:RotationalPole} and the polarization
cancellation rules \eqref{eq:PolarizationCancellationRules},
we decompose the graviton polarization measure as
$\mu_N^{(2)}=\mu_{P_S}+\mu_{P_R}$, with
\begin{align}
\label{eq:Npoles}
    \mu_{P_S}(\lambda)
    &=
    \frac{1}{2\pi i}
    \left[
        \frac{1}{\lambda-i(v-1)}
        -
        \frac{1}{\lambda+i(u-1)}
    \right]~,
    && |k|\geq2~,\\ \label{eq:RotationalPolarizationMeasure}
    \mu_{P_R}(\lambda)
    &=
    \frac{1}{2\pi i}
    \left[
        \frac{1}{\lambda-i(v+1)}
        -
        \frac{1}{\lambda+i(u+1)}
    \right]~,
    && |k|\geq1~.
\end{align}
Similarly, from the ghost polarization factor
\eqref{eq:PolarizationFactors}, we obtain
\begin{equation}
\label{eq:Npole1}
    \mu_N^{(1)}(\lambda)
    =
    \frac{1}{2\pi i}
    \left[
        \frac{1}{\lambda-iv}
        -
        \frac{1}{\lambda+iu}
    \right]~,
    \qquad |k|\geq1~.
\end{equation}
Each polarization contribution is understood to vanish
outside its allowed range.

Recall from Section~\ref{sec:spin-2 spectral} that, unlike
the shifted scalar contribution, the poles and zeros of
the polarization factor are not generally related by
reflection. To evaluate their individual contributions
to the continuum determinant,
\begin{equation}
\label{eq:SpinContinuumDeterminant}
    \log Z_{\rm cont}^{(s)}(x)
    =
    -\frac12\int_{\mathbb R}d\lambda\,
    \mu^{(s)}(\lambda)\log(\lambda^2+x^2)~,
\end{equation}
it is convenient to exploit the first-order formulation
of the kinetic operator in \eqref{eq:SpinKineticOperator}.
Using the factorization
\begin{equation}
\label{eq:HelicityKernelFactorization}
    \log(\lambda^2+x^2)
    =
    \log(x+i\lambda)+\log(x-i\lambda)~,
    \qquad x>0~,
\end{equation}
we introduce the two helicity factors,
\begin{equation}
\label{eq:Zpm}
\begin{aligned}
    \log Z_-^{(s)}(x)
    &=
    -\frac12\int_{\mathbb R}d\lambda\,
    \mu^{(s)}(\lambda)\log(x+i\lambda)~,\\
    \log Z_+^{(s)}(x)
    &=
    -\frac12\int_{\mathbb R}d\lambda\,
    \mu^{(s)}(\lambda)\log(x-i\lambda)~,
\end{aligned}
\end{equation}
such that $Z_{\rm cont}^{(s)}=Z_-^{(s)}Z_+^{(s)}$. The terminology refers to the first-order factorization of the kinetic operator rather than to a decomposition of the spectral integral according to the sign of \(\lambda\). Notice that the logarithmic kernels entering the two
helicity factors have branch points at $\lambda=+ix$
and $\lambda=-ix$, respectively.

Consider now a finite set of scattering singularities away
from the real axis, with corresponding spectral measure
\begin{equation}
\label{eq:GenericPoleMeasure}
    \mu^{(s)}(\lambda)
    =
    \frac{1}{2\pi i}
    \sum_p\frac{r_p}{\lambda-p}~,
    \qquad \sum_p r_p=0~,
\end{equation}
where $r_p=-1$ if $p$ is a pole of the scattering matrix
and $r_p=+1$ if it is a zero, as follows from
\eqref{eq:spectralU}. The condition $\sum_p r_p=0$
ensures that the measure decays as $\mathcal O(\lambda^{-2})$
at large $\lambda$.

As in the derivation of \eqref{eq:Iresidue}, we differentiate
with respect to $x$ while keeping the scattering data fixed.
The logarithmic branch points then become simple poles of
the respective integrands. Closing each integration contour
in the half-plane opposite to the pole of its kernel, we obtain
\begin{equation}
\begin{aligned}
    \frac{\partial}{\partial x}\log Z_-^{(s)}
    &=
    -\frac{1}{4\pi i}
    \sum_p r_p
    \int_{\mathbb R}
    \frac{d\lambda}{(\lambda-p)(x+i\lambda)}
    =
    \frac12
    \sum_{{\rm Im}\,p<0}
    \frac{r_p}{x+ip}~,
    \\[6pt]
    \frac{\partial}{\partial x}\log Z_+^{(s)}
    &=
    -\frac{1}{4\pi i}
    \sum_p r_p
    \int_{\mathbb R}
    \frac{d\lambda}{(\lambda-p)(x-i\lambda)}
    =
    -\frac12
    \sum_{{\rm Im}\,p>0}
    \frac{r_p}{x-ip}~.
\end{aligned}
\end{equation}
Integrating back with respect to $x$, we find
\begin{equation}
\label{eq:HalfPlaneFactors}
    \log Z_-^{(s)}
    =
    \frac12
    \sum_{{\rm Im}\,p<0}
    r_p\log(x+ip)~,\quad 
    \log Z_+^{(s)}
    =
    -\frac12
    \sum_{{\rm Im}\,p>0}
    r_p\log(x-ip)~.
\end{equation}
As in the toy model, the integration constants are fixed
by the large-$x$ behavior of the original spectral integrals,
\begin{equation}
    \log Z_\pm^{(s)}(x)
    =
    -\frac12\log x
    \int_{\mathbb R}d\lambda\,\mu^{(s)}(\lambda)
    +o(1)~.
\end{equation}
Indeed, using $\sum_p r_p=0$, the integrated spectral weight
is given by
\begin{equation}
\label{eq:IntegratedSpectralWeight}
    \int_{\mathbb R}d\lambda\,\mu^{(s)}(\lambda)
    =
    -\sum_{{\rm Im}\,p<0}r_p
    =
    \sum_{{\rm Im}\,p>0}r_p~,
\end{equation}
which reproduces the large-$x$ behavior of both helicity
factors.

We can therefore summarize the contributions of scattering
poles and zeros as follows:
\begin{equation}
\label{eq:ContinuumPoleFactors}
    \begin{array}{c|cc}
     & {\rm Im}\,p<0 & {\rm Im}\,p>0 \\[3pt]
     & Z_-^{(s)} & Z_+^{(s)} \\[4pt]
    \hline
    \text{Pole of }S_s
    & (x+ip)^{-1/2} & (x-ip)^{1/2} \\[6pt]
    \text{Zero of }S_s
    & (x+ip)^{1/2} & (x-ip)^{-1/2}
    \end{array}
\end{equation}
This prescription generalizes the result \eqref{eq:Iresidue}
to spectral measures for which the scattering poles and
zeros are not related by reflection. In particular, each
scattering singularity contributes to the helicity factor
whose logarithmic branch point lies in the opposite
half-plane. Consequently, when a scattering pole crosses
the real axis, its continuum contribution changes from
one helicity factor to the other.

We can now apply this prescription to the remaining
polarization contributions to the gravitational determinant.

\paragraph{Cancellation of the rotational and ghost polarization
contributions.}

Let us first consider the rotational and ghost polarization
measures in \eqref{eq:RotationalPolarizationMeasure} and \eqref{eq:Npole1}.
Recall from Section~\ref{sec:poles} that the rotational
pole remains in the lower half-plane throughout the
physical temperature range. The same is true of the ghost
polarization pole, since $\operatorname{Re}u>0$ for the
allowed Matsubara numbers at positive temperature.
The corresponding scattering zeros remain in the upper
half-plane.

Applying the prescription \eqref{eq:ContinuumPoleFactors}
to the rotational polarization, for which $x=1$, and the
ghost polarization, for which $x=2$, we obtain, respectively,
\begin{align}
    Z_{\rm cont}^{(P_R)}
    &=
    [1+(u+1)]^{-1/2}[1+(v+1)]^{-1/2}
=
    \frac{1}{\sqrt{(u+2)(v+2)}}~,
    \label{eq:RotationalContinuumFactor}\\[6pt]
    Z_{\rm cont,N}^{(1)}
    &=
    (2+u)^{-1/2}(2+v)^{-1/2}
    =
    \frac{1}{\sqrt{(u+2)(v+2)}}~.
    \label{eq:GhostPolarizationContinuumFactor}
\end{align}
We see that the contribution of the rotational pole to $Z_-$
coincides with that of the ghost polarization pole, while
the contribution of their respective scattering zeros to
$Z_+$ also coincides. Moreover, according to the polarization
cancellation rules \eqref{eq:PolarizationCancellationRules},
both contributions are present for precisely the same range
of Matsubara numbers, $|k|\geq1$. Consequently, the cancellation
occurs separately in each helicity factor and in every allowed
Fourier sector,
\begin{equation}
\label{eq:RotationalGhostCancellation}
    \left.\log Z_{\rm cont}\right|_{P_R+{\rm gh},N}
    =
    \sum_{\substack{|k|\geq1\\l\in\mathbb Z}}
    \log\frac{Z_{\rm cont}^{(P_R)}}{Z_{\rm cont,N}^{(1)}}=0~.
\end{equation}

The absence of an additional rotational contribution to
the near-extremal BTZ partition function is consistent
with the CFT analysis of \cite{Ghosh:2019rcj}. From the
gravitational perspective, cancellations between the
graviton and ghost sectors have been established using
the quasinormal-mode representation of the determinant
\cite{Castro:2017mfj,Kapec:2024zdj}. The apparent tension
between this result and the existence of rotational zero
modes in the extremal throat has motivated further
investigations of their asymptotic behavior, normalizability,
and sensitivity to boundary conditions
\cite{Kolanowski:2024zrq,Acito:2025hka,
Bac:2026eqj,Despontin:2026xzg,Banerjee:2026pad}.

Our spectral description allows us to understand the absence
of the rotational contribution from a different perspective.
As established in Section~\ref{sec:ComplexNormalizability},
the rotational modes are not square-integrable with respect
to the radial norm \eqref{eq:RadialScatteringNorm} and
therefore do not contribute to the discrete spectrum.
Nevertheless, as scattering resonances, they give rise to
a nonvanishing continuum contribution, given by
\eqref{eq:RotationalContinuumFactor}. It is only upon
including the ghost polarization that this contribution
is removed from the gravitational partition function, as
demonstrated in \eqref{eq:RotationalGhostCancellation}.

Thus, the absence of rotational bound states and the
cancellation of their continuum contribution are two
distinct ingredients in understanding the rotational sector.

\paragraph{Surviving contribution.}

Combining the two cancellations
\eqref{eq:ScalarGhostCancellation} and
\eqref{eq:RotationalGhostCancellation}, we find that the
continuum contribution to the gravitational determinant
is entirely determined by the Schwarzian polarization
measure \eqref{eq:Npoles}.

Moreover, the shifted scalar poles and the ghost
polarization pole remain in the lower half-plane, as does
the rotational pole. The only discrete contribution
therefore originates from the Schwarzian modes satisfying
the square-integrability condition
\eqref{eq:SchwarzianBoundStateRange}, whose kinetic
eigenvalues $E_S=u(2-u)$ were obtained in
\eqref{eq:SchwarzianKineticValue}. Using these results in
\eqref{eq:GravitySpectralDecomposition}, we obtain
\begin{equation}
\label{eq:SchwarzianSpectralDeterminant}
    \log Z_{\rm 1-loop}
    ={}
    -\frac12
    \sum_{\substack{|k|\geq2\\l\in\mathbb Z}}
    \int_{\mathbb R}d\lambda\,
    \mu_{P_S}(\lambda)\log(\lambda^2+1)
    -\frac12
    \sum_{\substack{2\leq|k|<T_R/T\\l\in\mathbb Z}}
    \log\big[u_{kl}(2-u_{kl})\big]~.
\end{equation}
The sums are understood with the same determinant
regularization prescription employed in the preceding
calculations. Notice that the discrete contribution is
present only for $T<T_R/2$, as otherwise no Matsubara
number satisfies the bound-state condition
$2\leq|k|<T_R/T$ and the second sum is empty.
At temperatures for which a Schwarzian pole lies on
the real axis, the continuum integral requires a limiting
prescription, which we will discuss in the following
subsection.

The BTZ one-loop partition function has been obtained
using heat kernels \cite{Giombi:2008vd,David:2009xg},
quasinormal modes
\cite{Denef:2009kn,Datta:2011za,Castro:2017mfj},
and Selberg zeta functions
\cite{Keeler:2018lza,Keeler:2019wsx}. However, these
representations do not explicitly resolve the continuous
and discrete spectral contributions on the complex
Euclidean section. In particular, the spectral analyses
of real Euclidean BTZ
\cite{Acosta:2021oqt,Kapec:2024zdj} reconstruct the
partition function entirely from the continuous spectrum.

To our knowledge, \eqref{eq:SchwarzianSpectralDeterminant}
provides the first explicit decomposition of the gravitational
one-loop determinant into its continuous and discrete spectral
contributions in complex Euclidean BTZ at finite temperature.
We have thus reduced the gravitational determinant to the
spectral contribution of a single polarization family,
including its non-axisymmetric KK completion.

It remains to understand how the continuous and discrete
contributions combine as the Schwarzian poles cross the
real axis, which brings us back to the Levinson transition
encountered in Section~\ref{sec:toyModel}.

\subsection{Levinson theorem at one loop}
\label{sec:LevinsonOneLoop}

Recall from the quantum-mechanical toy model of
Section~\ref{sec:toyModel} that the emergence of a bound state
redistributes spectral weight between the continuous and discrete
spectra, as described by \eqref{eq:LevinsonWeight}, while
preserving the representation \eqref{eq:RobinResonanceDeterminant}
of the one-loop partition function. Using the spectral
decomposition \eqref{eq:SchwarzianSpectralDeterminant}, we can
now examine how this mechanism is realized in BTZ as we vary
the black hole parameters rather than the Robin boundary
condition.

At fixed Fourier labels with $|k|\geq2$, the Schwarzian
polarization measure \eqref{eq:Npoles} contains a scattering
pole at $\lambda_S=-i(u_{kl}-1)$ and a scattering zero at
$\lambda=i(v_{kl}-1)$. While the latter remains in the upper
half-plane, the former crosses the real axis at $m=1$, as
discussed in Section~\ref{sec:poles}. Using the integrated
spectral weight \eqref{eq:IntegratedSpectralWeight}, we obtain
\begin{equation}
    \int_{\mathbb R}d\lambda\,\mu_{P_S}(\lambda)
    =
    \begin{cases}
        1~, & m>1~,\\
        0~, & m<1~.
    \end{cases}
\end{equation}
Thus, as the Schwarzian pole enters the upper half-plane,
the relative continuum spectral weight decreases by one unit,
while a normalizable bound state emerges in accordance with
\eqref{eq:SchwarzianBoundStateRange}. Denoting by $N_{\rm b}$
the number of bound states in the corresponding Fourier sector,
we find the BTZ analogue of Levinson's theorem
\eqref{eq:LevinsonWeight},
\begin{equation}
\label{eq:BTZLevinsonWeight}
    N_{\rm b}
    +
    \int_{\mathbb R}d\lambda\,\mu_{P_S}(\lambda)
    =1~,
    \qquad m\neq1~.
\end{equation}

To understand the difference with the toy model, let us
consider the axisymmetric sector, for which $u_{k0}=m$
and $v_{k0}=2|k|-m$. The even part of the polarization
measure \eqref{eq:Npoles} is given by
\begin{equation}
\label{eq:SchwarzianEvenSpectralMeasure}
    \mu_{P_S}^{\rm even}(\lambda)
    =
    \frac{1}{2\pi}
    \left[
    \frac{v_{k0}-1}
    {\lambda^2+(v_{k0}-1)^2}
    -
    \frac{1-m}
    {\lambda^2+(1-m)^2}
    \right]~.
\end{equation}
Upon identifying $\gamma=1-m$, the second term reproduces
one half of the spectral measure \eqref{eq:RobinSpectralMeasure}
of the toy model. Since we now integrate over the entire real
axis, this term accounts for precisely the same redistribution
of spectral weight as in the Robin model. The difference
between the conserved relative spectral weights in
\eqref{eq:LevinsonWeight} and \eqref{eq:BTZLevinsonWeight}
originates from the first term, associated with the scattering
zero, which provides an additional contribution of $1/2$ and
does not undergo a Levinson transition.

For the non-axisymmetric modes, the definitions of $u_{kl}$
and $v_{kl}$ in \eqref{eq:ChiralMomentumU} and
\eqref{eq:ChiralMomentumV} imply that introducing a nonzero
angular mode number amounts to translating the polarization
measure,
\begin{equation}
\label{eq:SchwarzianMeasureTranslation}
    \mu_{P_S,kl}(\lambda)
    =
    \mu_{P_S,k0}
    \left(\lambda+\frac{\epsilon_k l}{r_+}\right)~.
\end{equation}
While this translation leaves the integrated spectral weight
unchanged, it displaces the point at which the Schwarzian
pole crosses the real axis. Thus, for $l\neq0$, the Levinson
transition occurs in the interior of the continuum rather
than at its threshold, as in the complex Robin example
discussed in Section~\ref{sec:toyModel}.

Denoting the position of the Schwarzian pole at the crossing
by $\lambda_\ast=-\epsilon_k l/r_+^\ast$, where $r_+^\ast$
is the value of $r_+$ at $m=1$, we obtain, in the
distributional sense,
\begin{equation}
\label{eq:BTZLevinsonJump}
    \lim_{m\to1^-}\mu_{P_S,kl}(\lambda)
    -
    \lim_{m\to1^+}\mu_{P_S,kl}(\lambda)
    =
    -\delta(\lambda-\lambda_\ast)~.
\end{equation}
Hence, the unit of spectral weight transferred from the
continuous to the discrete spectrum is localized at the
point where the Schwarzian pole crosses the real axis.

Using this distributional identity in the spectral
representation \eqref{eq:SchwarzianSpectralDeterminant},
we find that the change in the continuum contribution
at fixed Fourier labels is given by
\begin{equation}
    \lim_{m\to1^-}\log Z_{\rm cont}
    -
    \lim_{m\to1^+}\log Z_{\rm cont}
    =
    \frac12\log(1+\lambda_\ast^2)~,
\end{equation}
which is precisely compensated by the contribution of the
emerging bound state,
\begin{equation}
    \lim_{m\to1^-}\log Z_{\rm b.s.}
    =
    -\frac12\log(1+\lambda_\ast^2)~.
\end{equation}

For the axisymmetric modes, $\lambda_\ast=0$, so both the discontinuity of the continuum contribution and the contribution of the emerging bound state vanish at the crossing, despite the redistribution of spectral weight. For the non-axisymmetric modes, however,
the continuum contribution exhibits a finite discontinuity,
which is exactly compensated by the emerging bound state.

Thus, in both cases, the redistribution of spectral weight
ensures the continuity of the complete one-loop contribution
across the Levinson transition.\footnote{
At $m=1$, the scattering pole lies on the integration contour
and the corresponding tensor profile is not square-integrable,
as established in \eqref{eq:SchwarzianBoundStateRange}.
Defining the continuum integral by its Cauchy principal value
gives the average of its two one-sided limits. Reproducing the
common limit of the complete one-loop contribution then
requires an additional term $-\frac14\log(1+\lambda_\ast^2)$
in $\log Z_{\rm 1-loop}$, corresponding to half weight for
the crossing state. As in the threshold prescription discussed
in Section~\ref{sec:toyModel}, this should not be interpreted
as the Gaussian contribution of a normalizable bound state.
}
We will now see how the helicity decomposition allows us
to establish a stronger result: the combined contributions
of the continuous and discrete spectra admit the same
analytic representation on either side of the transition.

Using the helicity factors defined in \eqref{eq:Zpm} and
the prescription \eqref{eq:ContinuumPoleFactors} with $x=1$,
we obtain the continuum contribution of the Schwarzian pole
on either side of the Levinson transition,
\begin{equation}
\label{eq:SchwarzianPoleHelicityFactors}
\begin{aligned}
    Z_{-,{\rm cont,pole}}
    &=
    \begin{cases}
        (1+i\lambda_S)^{-1/2}~, & m>1~,\\
        1~, & m<1~,
    \end{cases}\\[6pt]
    Z_{+,{\rm cont,pole}}
    &=
    \begin{cases}
        1~, & m>1~,\\
        (1-i\lambda_S)^{1/2}~, & m<1~.
    \end{cases}
\end{aligned}
\end{equation}
The logarithm of their product reproduces the two branches
of \eqref{eq:Iresidue} obtained in the toy model, with $M=1$.
The helicity decomposition makes explicit that, once the
Schwarzian pole crosses the real axis, it contributes to
$Z_+$ rather than $Z_-$.

For $m<1$, we must also include the Gaussian contribution
of the emerging bound state,
$Z_{\rm b.s.}=(1+\lambda_S^2)^{-1/2}$. Using the factorization
\eqref{eq:HelicityKernelFactorization}, we write
$Z_{\rm b.s.}=Z_{-,{\rm b.s.}}Z_{+,{\rm b.s.}}$, where
\begin{equation}
\label{eq:SchwarzianBoundHelicityFactors}
    Z_{-,{\rm b.s.}}=(1+i\lambda_S)^{-1/2}~,
    \qquad
    Z_{+,{\rm b.s.}}=(1-i\lambda_S)^{-1/2}~.
\end{equation}
Combining \eqref{eq:SchwarzianPoleHelicityFactors} and
\eqref{eq:SchwarzianBoundHelicityFactors}, with the branches
chosen consistently with the analytic continuation, we obtain
for $m<1$,
\begin{equation}
\label{eq:HelicityLevinsonCompensation}
\begin{aligned}
    Z_{-,{\rm cont,pole}}Z_{-,{\rm b.s.}}
    &=(1+i\lambda_S)^{-1/2}~,\\
    Z_{+,{\rm cont,pole}}Z_{+,{\rm b.s.}}
    &=1~.
\end{aligned}
\end{equation}
The first relation shows that the contribution previously
contained in the continuous spectrum is now obtained from
the bound state. The second relation shows that the
continuum shadow cancels the other helicity factor in the
Gaussian contribution of the bound state. Thus, although
the spectral origin of the contributions changes, their
combined expression in each helicity factor remains the same.

Recombining the two helicity factors for $m<1$, we find
\begin{equation}
\label{eq:BTZLevinsonOneLoop}
    (1-i\lambda_S)^{1/2}
    (1+\lambda_S^2)^{-1/2}
    =
    (1+i\lambda_S)^{-1/2}~.
\end{equation}
The resulting expression is precisely the analytic continuation
of the resonance contribution obtained before the pole crossing,
in direct analogy with \eqref{eq:RobinResonanceDeterminant}.
We refer to this compensation between the continuous and
discrete contributions to the determinant as the
\emph{Levinson theorem at one loop}.

It remains to include the contribution of the scattering
zero at $\lambda=i(v_{kl}-1)$ in \eqref{eq:Npoles}. Since
this zero remains in the upper half-plane, its contribution
follows directly from \eqref{eq:ContinuumPoleFactors}
with $x=1$,
\begin{equation}
\label{eq:SchwarzianZeroContribution}
    Z_{+,{\rm cont,zero}}=v_{kl}^{-1/2}~.
\end{equation}
Unlike the continuum shadow in \eqref{eq:BTZLevinsonOneLoop},
this contribution is present on both sides of the Levinson
transition.

Combining this result with \eqref{eq:SchwarzianPoleHelicityFactors}
and \eqref{eq:HelicityLevinsonCompensation}, and using
$1+i\lambda_S=u_{kl}$, we obtain the complete helicity factors
at fixed Fourier labels,
\begin{equation}
\label{eq:SchwarzianCompleteHelicityFactors}
    Z_-=u_{kl}^{-1/2}~,
    \qquad
    Z_+=v_{kl}^{-1/2}~,
\end{equation}
independently of whether the corresponding Schwarzian mode
is a scattering resonance or a bound state. Consequently,
the gravitational determinant
\eqref{eq:SchwarzianSpectralDeterminant} reduces to
\begin{equation}
\label{eq:BTZLevinsonDeterminant}
    \log Z_{\rm 1-loop}
    =
    -\frac12
    \sum_{\substack{|k|\geq2\\l\in\mathbb Z}}
    \left[\log u_{kl}+\log v_{kl}\right]~.
\end{equation}

As in the scalar calculation of Section~\ref{sec:scalar},
we evaluate the angular products using the regularized
identity \eqref{eq:RegularizedAngularProduct}. Using the
definitions \eqref{eq:ChiralMomentumU} and
\eqref{eq:ChiralMomentumV} together with
\eqref{eq:ChiralTemperatureRelations}, and suppressing
the exponential normalization factors, we obtain
\begin{equation}
    \prod_{l\in\mathbb Z}u_{kl}
    \propto 1-q_L^{|k|}~,
    \qquad
    \prod_{l\in\mathbb Z}v_{kl}
    \propto 1-q_R^{|k|}~.
\end{equation}
Collecting the contributions from both signs of $k$,
we recover the BTZ one-loop partition function introduced
in \eqref{eq:BTZPartitionFunction},
\begin{equation}
\label{eq:BTZRecoveredPartitionFunction}
    Z_{\rm 1-loop}
    =
    \prod_{k=2}^{\infty}\frac{1}{1-q_L^k}
    \prod_{k=2}^{\infty}\frac{1}{1-q_R^k}~.
\end{equation}
The lower limit of the products is inherited from the
polarization cancellation rules
\eqref{eq:PolarizationCancellationRules}, while the left-
and right-moving factors originate from the helicity
factors $Z_-$ and $Z_+$, respectively, in
\eqref{eq:SchwarzianCompleteHelicityFactors}. In particular,
the right-moving factor originates entirely from the
scattering zeros, whereas the spectral origin of the
left-moving contributions depends on whether the
corresponding Schwarzian modes are scattering resonances
or bound states.

Our spectral derivation of \eqref{eq:BTZRecoveredPartitionFunction}
allows us to reconcile two seemingly different descriptions
of gravitational fluctuations around BTZ. While
\cite{Kapec:2024zdj} reconstructed the one-loop partition
function entirely from the continuous spectrum, the analyses
in \cite{Kolanowski:2024zrq,Acito:2025hka} exhibit normalizable
Schwarzian modes with discrete eigenvalues.

Recall from Section~\ref{sec:poles} that the Schwarzian poles
remain in the lower half-plane on the real Euclidean section,
consistently with the absence of a discrete spectrum. Upon
continuation to the complex Euclidean section, the poles
satisfying \eqref{eq:SchwarzianBoundStateRange} become
normalizable bound states, as established in
Section~\ref{sec:ComplexNormalizability}.

When scattering poles cross the integration contour,
analytically continuing the continuum determinant from the
real Euclidean section is not equivalent to evaluating the
continuum determinant on the complex Euclidean section.
According to \eqref{eq:BTZLevinsonOneLoop}, the difference
between these two operations is accounted for by the
contribution of the emerging bound states. Schematically,
\begin{equation}
\label{eq:AnalyticContinuationSpectralDecomposition}
    \operatorname{AC}\!\left[Z_{\rm cont}^{\rm real}\right]
    =
    Z_{\rm cont}^{\rm complex}
    Z_{\rm b.s.}^{\rm complex}~,
\end{equation}
where $\operatorname{AC}$ denotes analytic continuation
from the real to the complex Euclidean section. Thus, the
existence of Schwarzian bound states on the complex
Euclidean section is compatible with the reconstruction
of the partition function entirely from the continuous
spectrum on the real Euclidean section.

This also clarifies the relation between the quasinormal-mode
representation of the determinant and its spectral
decomposition. As demonstrated by \eqref{eq:BTZLevinsonOneLoop},
the factor associated with a scattering pole retains the same
analytic representation across the Levinson transition,
even though its spectral origin changes. Consequently,
recovering the correct partition function through the DHS
representation does not, by itself, establish the existence
or absence of normalizable nearly gapless modes.

Having understood how the spectral decomposition of the
partition function changes across a Levinson transition,
it remains to understand its nonanalytic behavior near
extremality. Recall from Section~\ref{sec:toyModel} that
a singular contribution to the partition function can arise
when a scattering pole approaches a branch point of the
logarithmic kernel rather than when it crosses the real axis.

In particular, according to \eqref{eq:BTZLevinsonOneLoop}
and \eqref{eq:ComplexChiralMomentum}, the contribution of
the Schwarzian pole is controlled by its displacement
from the branch point at $\lambda=i$,
\begin{equation}
\label{eq:SchwarzianBranchPointDisplacement}
    1+i\lambda_S
    =
    i(\lambda_S-i)
    =
    u_{kl}
    =
    |k|\frac{T}{T_R}
    -i\frac{\epsilon_k l}{r_+}~.
\end{equation}
As anticipated in Section~\ref{sec:poles}, at fixed Fourier
labels and finite nonzero $T_R$, only the axisymmetric
members of the Schwarzian family approach this branch point
in the extremal limit.

Unlike in the toy model, however, the number of axisymmetric
Schwarzian bound states determined by
\eqref{eq:SchwarzianBoundStateRange} grows as the temperature
is lowered. To understand the logarithmic correction near
extremality, we must therefore examine the collective
contribution of the Schwarzian poles accumulating near the
branch point. This is the subject of the following subsection.

\subsection{Spectral origin of the Schwarzian prefactor}

We now use the spectral representation
\eqref{eq:SchwarzianSpectralDeterminant} to understand how
the logarithmic correction in \eqref{eq:BTZLowTemperatureAsymptotics}
emerges from the exact finite-temperature spectrum, thereby
addressing the difficulty encountered in the perturbative
calculation \eqref{eq:SchwarzianPerturbativeDeterminant}.

Although the rotational sector is absent from
\eqref{eq:SchwarzianSpectralDeterminant} owing to the
exact cancellation established in
\eqref{eq:RotationalGhostCancellation}, it is instructive
to compare the analytic structure of the individual pole
contributions. According to
\eqref{eq:SchwarzianBranchPointDisplacement}
and \eqref{eq:RotationalContinuumFactor}, these contributions
are controlled by $1+i\lambda_S=u_{kl}$ and
$1+i\lambda_R=u_{kl}+2$, respectively.
While the axisymmetric rotational poles approach
$\lambda=-i$, their continuum contribution is controlled
by the logarithmic branch point at $\lambda=+i$.
This illustrates that the approach of a scattering pole
to a zero of the kinetic spectral function does not
necessarily give rise to a singular determinant factor.
In contrast, the axisymmetric Schwarzian poles approach
precisely the branch point controlling their contribution
to the determinant.

Introducing $\epsilon=T/T_R$, we consider the limit
$\epsilon\to0$ at fixed nonzero $T_R$. From
\eqref{eq:SpinTwoPoles}, the axisymmetric Schwarzian poles
with positive Matsubara numbers are located at
$\lambda_{S,k}=i(1-k\epsilon)$, with $k\geq2$.
Since the separation between consecutive poles is proportional
to the temperature, the number of Schwarzian poles within a
fixed distance from the branch point at $\lambda=i$ grows
as $T^{-1}$. According to the bound-state condition
\eqref{eq:SchwarzianBoundStateRange}, the poles satisfying
$k\epsilon<1$ belong to the discrete spectrum. Notice,
however, that while the poles approach the branch point
at fixed Matsubara number as $T\to0$, those with
$k\sim\epsilon^{-1}$ remain at a finite distance from it.
The accumulation of Schwarzian poles near the branch point
thus provides a spectral interpretation of the nonuniformity
of the extremal limit discussed in Section~\ref{sec:subBTZ}.

To account for their collective contribution, we retain
the exact finite-temperature spectrum. Let $K$ denote
the highest Matsubara number for which the axisymmetric
Schwarzian mode is normalizable, namely the largest
integer satisfying $K\epsilon<1$. The growth of $K$
as $T_R/T$ reflects the successive emergence of
Schwarzian bound states through Levinson transitions.
Including both signs of the Matsubara number, we obtain
from \eqref{eq:SchwarzianBoundHelicityFactors}
\begin{equation}
\label{eq:SchwarzianBoundStateProduct}
    Z_{\rm b.s.}^{(l=0)}
    =
    \prod_{k=2}^{K}
    \frac{1}{k\epsilon(2-k\epsilon)}~.
\end{equation}
Unlike in the perturbative determinant
\eqref{eq:SchwarzianPerturbativeDeterminant}, the upper
limit of this product is determined by the normalizability
condition rather than by a regularization prescription.

The two factors in the denominator originate from the
helicity factors $Z_-$ and $Z_+$, respectively. Only the
former becomes singular in the extremal limit at fixed
Matsubara number. Using Stirling's formula and
$K=\epsilon^{-1}+\mathcal O(1)$, we find
\begin{equation}
    -\sum_{k=2}^{K}\log(k\epsilon)
    =
    -\log K!-(K-1)\log\epsilon
    =
    \frac1\epsilon+\frac32\log\epsilon+\mathcal O(1)~.
\end{equation}
In particular, the lower limit $k=2$, inherited from the
polarization cancellation rules
\eqref{eq:PolarizationCancellationRules}, is essential:
the exclusion of $|k|=1$ adds $\log\epsilon$ to the result
obtained from a tower starting at $k=1$.

The remaining helicity factor is regular throughout the
bound-state range. Applying the Euler--Maclaurin formula,
we obtain
\begin{equation}
    -\sum_{k=2}^{K}\log(2-k\epsilon)
    =
    -\frac{2\log2-1}{\epsilon}+\mathcal O(1)~,
\end{equation}
where the coefficient follows from the integral
$\int_0^1dm\,\log(2-m)$. Combining the two contributions
gives
\begin{equation}
\label{eq:SchwarzianBoundStateAsymptotics}
    \log Z_{\rm b.s.}^{(l=0)}
    =
    (2-2\log2)\frac{T_R}{T}
    +\frac32\log\left(\frac{T}{T_R}\right)
    +\mathcal O(1)~.
\end{equation}

We have thus reproduced the logarithmic coefficient in
\eqref{eq:SchwarzianPerturbativeDeterminant} without zeta
regularizing the Matsubara tower. Its origin within the axisymmetric bound-state sector is now
manifest: it arises entirely from the helicity factor $Z_-$,
which is controlled by the vanishing factor $k\epsilon$ in the
kinetic eigenvalue $E_S=k\epsilon(2-k\epsilon)$ at fixed $k$.
This explains why the perturbative lifting of the
Schwarzian zero modes captures the correct logarithmic
coefficient despite the nonuniformity of the eigenvalue
expansion.

Although each individual bound state enhances the partition
function as extremality is approached, resumming the
finite-temperature tower gives rise to the vanishing
prefactor $T^{3/2}$ multiplying an exponentially growing
contribution. The logarithmic coefficient is therefore
a collective property of the accumulating axisymmetric
Schwarzian bound-state poles.

To establish that \eqref{eq:SchwarzianBoundStateAsymptotics}
accounts for the complete logarithmic correction, we must
examine the remaining contributions to the spectral
determinant. For the non-axisymmetric bound states, the
nonzero angular momentum prevents their poles from
approaching the logarithmic branch point. Similarly,
introducing the rescaled Matsubara variable $m=k\epsilon$,
the continuum shadows involve $2-m\geq1$, while the
uncrossed Schwarzian poles involve $m\geq1$. Finally,
the scattering zeros reproduce the right-moving factor,
which is temperature independent at fixed $T_R$.

As shown explicitly in Appendix~\ref{app:SpectralLowTemperature},
the regularity of the corresponding angular products
allows us to apply the Euler--Maclaurin formula directly,
without generating additional logarithmic terms. The
logarithmic coefficient obtained in
\eqref{eq:SchwarzianBoundStateAsymptotics} therefore
accounts for the complete logarithmic correction to
the one-loop partition function.

Although the remaining spectral contributions do not
modify the logarithmic coefficient, they are essential
for recovering the complete near-extremal partition
function. Combining the discrete and continuous
contributions obtained in
\eqref{eq:SchwarzianDiscreteSpectrumAsymptotics} and
\eqref{eq:BTZContinuumAsymptotics}, respectively, the
$K$-dependent normalization terms cancel, while the
remaining integrals combine into
\begin{equation}
    \log Z_{\rm 1-loop}
    =
    -\frac1\epsilon\int_0^\infty dm\,g(m;r_0)
    +\frac32\log\epsilon+\mathcal O(1)~,
\end{equation}
where $g(m;r_0)=\log(1-e^{-2\pi r_0m})$ was introduced
in \eqref{eq:AngularProductLogDecomposition}.
Using $-\int_0^\infty dm\,g(m;r_0)=\pi/(12r_0)$,
together with $r_0=\pi T_R$ at extremality and
$\epsilon=T/T_R$, we finally obtain
\begin{equation}
\label{eq:BTZSpectralLowTemperature}
    \log Z_{\rm 1-loop}
    =
    \frac{1}{12T}+\frac32\log T+\mathcal O(1)~.
\end{equation}
Since $T\simeq2T_L$ in the near-extremal limit, this
agrees with the asymptotic expansion
\eqref{eq:BTZLowTemperatureAsymptotics} obtained from
the modular properties of the Dedekind eta function.

Our spectral derivation reveals that, while the
inverse-temperature term receives contributions from both
the continuous and discrete spectra, the logarithmic term
originates entirely from the axisymmetric Schwarzian bound
states. Whereas the Levinson transition accounts for the
emergence of these normalizable states, the accumulation
of their scattering poles near the logarithmic branch point
provides the spectral mechanism responsible for the
characteristic Schwarzian prefactor $T^{3/2}$.

\section{Discussion}
\label{sec:discussion}

The Schwarzian and rotational modes of BTZ provide a
particularly instructive example of the difficulties
encountered when attempting to infer the low-temperature
spectrum of a black hole from its extremal throat.
Although the axisymmetric members of both families
become nearly gapless as extremality is approached,
their spectral interpretations at finite temperature
are different. Within the radial spectral problem
formulated in this work, both families originate as
scattering resonances, but only the Schwarzian poles
undergo a Levinson transition. The existence of a finite
Schwarzian tower at positive temperature is therefore
a property of the spectral problem itself. In particular,
as discussed in Section~\ref{sec:ComplexNormalizability},
the restriction
\begin{equation*}
    2\leq |k|<\frac{T_R}{T}
\end{equation*}
must be distinguished from the condition that the metric
fluctuations remain subleading with respect to the
background and from the convergence of their ultralocal
pairing. The latter can remain finite even when the
corresponding fluctuation does not belong to the radial
Hilbert space, owing to the cancellations associated
with its polarization structure.

The distinction between bound states and scattering
resonances is equally important when determining how
these fluctuations contribute to the gravitational
partition function. While the rotational modes do not
give rise to a discrete contribution, their scattering
poles encode a nonvanishing modification of the continuum
density of states. It is only upon including the ghost
polarization that their contribution to the gravitational
determinant cancels. In the Schwarzian sector, on the
other hand, the emergence of bound states is accompanied
by a modification of the continuum contribution.
As shown in Section~\ref{sec:LevinsonOneLoop}, the
compensation between these two contributions preserves
the analytic representation of the determinant across
the Levinson transition. This explains how the
reconstruction of the BTZ partition function entirely
from the continuous spectrum on the real Euclidean
section is compatible with the existence of normalizable
Schwarzian bound states on the complex section.
More generally, within this construction, recovering
the correct determinant from the quasinormal-mode
representation does not by itself establish the spectral
interpretation of the modes entering it.

The Levinson transition must nevertheless be distinguished
from the mechanism responsible for the logarithmic
correction near extremality. This distinction is
particularly apparent in the non-axisymmetric Schwarzian
modes, which undergo the same spectral transition as
their axisymmetric counterparts without becoming nearly
gapless. Conversely, the axisymmetric rotational poles
become nearly gapless, but their individual continuum
factors remain regular in the extremal limit.
Thus, neither the emergence of a bound state nor the
vanishing of the kinetic spectral value associated with
a scattering pole is sufficient, by itself, to produce
a singular determinant factor.
The relevant ingredient for the Schwarzian logarithmic
correction is the accumulation of axisymmetric bound-state
poles near the branch point of the logarithmic kernel.
By accounting for this accumulation using the exact
finite-temperature spectrum, we can understand why the
perturbative lifting of the Schwarzian zero modes
reproduces the correct logarithmic coefficient despite
the nonuniformity of the eigenvalue expansion discussed
in Section~\ref{sec:subBTZ}. The inverse-temperature
term, in contrast, receives contributions from both
the continuous and discrete spectra.

These observations bring us back to the question of
the validity of perturbation theory in the extremal
throat. From the perspective of the full spectral
problem, the Schwarzian zero modes are the extremal
limit of normalizable eigenfunctions, whereas the
rotational zero modes are obtained from scattering
resonances. How, then, can both families appear as
normalizable zero modes in the extremal throat?
As shown in Section~\ref{sec:ThroatNormalizability},
the Hermitian norms defined using the scattering and
fiber-adapted coframes need not define equivalent
spaces of square-integrable fluctuations, since the
two coframes are related by an asymptotically unbounded
complex orthogonal transformation. In the rotational
sector, normalizability in the fiber-adapted description
of the throat does not establish the existence of
a corresponding discrete eigenstate of the full
gravitational kinetic operator. This provides a spectral
explanation for the breakdown of conventional near-horizon
perturbation theory \cite{Bac:2026eqj, Despontin:2026xzg} and is consistent with the resolution
proposed in \cite{Despontin:2026xzg}, where the leading
temperature correction to the rotational kinetic spectral
value was recovered by allowing non-normalizable
corrections to the eigenfunctions and accounting for
the associated boundary flux.

An important ingredient in our analysis has been the
prescription of continuing the radial operator to the
complex Euclidean section while retaining its original
radial Hilbert space. The agreement between the motion
of the scattering poles, the normalizability of their
tensor profiles, and the exact one-loop partition
function supports this construction in BTZ. However,
the dependence of the Hermitian norm on the choice
of complex coframe raises a more general question
concerning the definition of the space of fluctuations
in the gravitational path integral around complex
geometries \cite{Kontsevich:2021dmb,Witten:2021nzp}.
In particular, it would be important to understand
whether the prescription adopted here admits a
covariant formulation and how it is related to the
choice of integration contour in the space of complex
metric fluctuations.

Having established the different spectral origins of
the Schwarzian and rotational modes, the question that
remains is how to incorporate the spectral information
of the full geometry into perturbation theory in the
extremal throat. This will be the subject of Part II
of this work \cite{PartII}, where we will revisit
the rotational modes in the context of modified
boundary conditions \cite{Compere:2013bya} and extend
our analysis to spin-1 fluctuations, for which the
corresponding scattering pole approaches the threshold
of the continuous spectrum. Our aim is to develop
a systematic prescription that accounts for the coupling
between the near-horizon and asymptotic regions, and
to understand from this perspective the nonvanishing
boundary flux encountered in \cite{Despontin:2026xzg}.
The spin-1 example may also shed light on the
difficulties encountered in the near-horizon analysis
of Chern--Simons gauge modes in AdS$_3$ supergravity
\cite{Bac:2026eqj}.

A natural extension of our analysis is to consider
higher-dimensional black holes for which the fluctuation
equations admit a separation of variables. Recent
developments in computing the connection coefficients
of Heun equations through their relation to irregular
conformal blocks and Seiberg--Witten theory
\cite{Aminov:2020yma,Bonelli:2022ten} have already proved
useful in studying quantum corrections near extremality
\cite{Arnaudo:2024bbd,Arnaudo:2025btb}.
An alternative approach developed in
\cite{CaboBizet:2026throats} relates the full spectral
problem to coupled hypergeometric problems in the near
and far regions, with their coupling encoded in Robin
boundary conditions. It would be interesting to combine
these developments with the scattering-theoretic perspective
of this work to investigate whether the spectral mechanisms
identified here also arise in higher-dimensional black
holes and under what circumstances their low-temperature
quantum fluctuations can be captured by perturbation
theory in the extremal throat.

Finally, it would be interesting to extend the scattering perspective developed in this work to other choices of gravitational boundary conditions, such as those considered in Refs. \cite{Godet:2020xpk,Detournay:2023zni,Chaturvedi:2020jyy,Lara:2026rat,Lara:2026rev,Perez:2016vqo,Cardenas:2024hah,Cardenas:2026xjj}. In particular, one may ask how different boundary conditions modify the pole structure of the $S$-matrix, whether new families of bound states or nearly gapless modes emerge, and to what extent the spectral mechanisms identified here are universal.

\section*{Acknowledgements}

I thank A. Castro, C. Toldo, S. Detournay, E. Despontin,
and M. Lenzi for useful discussions and collaboration
on related topics. I am particularly grateful to
A. Castro and C. Toldo for their valuable feedback on the
conceptual formulation of this work over the past year.
This work is supported by the MISU grant 40024018,
``Pushing horizons in Black Hole Physics''.
I also thank the Chen-Ning Yang Institute for Advanced
Study in Beijing for its hospitality during the early
stages of this work.

\paragraph{Statement of AI usage:} OpenAI ChatGPT and Anthropic Claude were used as research assistants throughout this work, including in the exploration of analytical approaches, mathematical derivations, symbolic and numerical checks, literature searches, and the refinement of the manuscript. All results presented in this work have been critically assessed and verified by the author, who takes full responsibility for their validity, physical interpretation, and presentation.

\appendix

\section{Low-temperature expansion of the spectral determinant}
\label{app:SpectralLowTemperature}

In this appendix, we evaluate the remaining contributions
to the spectral determinant in the near-extremal limit.
As in the main text, we introduce $\epsilon=T/T_R$,
$m=k\epsilon$, and denote by $K$ the highest Matsubara
number satisfying the normalizability condition
$K\epsilon<1$.

We evaluate the angular products using
\eqref{eq:RegularizedAngularProduct} with the normalization
\begin{equation}
\label{eq:SchwarzianAngularProductNormalization}
    \prod_{l\in\mathbb Z}^{\rm reg}
    \left(c-\frac{il}{r_+}\right)
    =
    2\sinh(\pi r_+c)~.
\end{equation}
This normalization follows from pairing the modes with
angular momenta $l$ and $-l$ and using the zeta-regularized
product $\prod_{l\geq1}^{\rm reg}(l/r_+)^2=2\pi r_+$.
Unlike in the derivation of
\eqref{eq:BTZRecoveredPartitionFunction}, we retain the
exponential normalization factors until the continuous
and discrete contributions have been combined. For this
purpose, we write
\begin{equation}
\label{eq:AngularProductLogDecomposition}
    \log[2\sinh(\pi r_+m)]
    =
    \pi r_+m+g(m;r_+)~,
    \qquad
    g(m;r_+)=\log(1-e^{-2\pi r_+m})~.
\end{equation}

Removing the axisymmetric factors from the angular
products in the discrete contribution
\eqref{eq:SchwarzianSpectralDeterminant} and including
both signs of the Matsubara number, we obtain
\begin{equation}
\label{eq:SchwarzianKKBoundStateProduct}
    \log Z_{\rm b.s.}^{(l\neq0)}
    =
    -\sum_{k=2}^{K}f(k\epsilon;r_+)~,
\end{equation}
where
\begin{equation}
\label{eq:SchwarzianKKDeterminantFunction}
    f(m;r_+)
    =
    \log\left[
    \frac{2\sinh(\pi r_+m)}{m}
    \frac{2\sinh\big(\pi r_+(2-m)\big)}{2-m}
    \right]~.
\end{equation}
Since $2\sinh(\pi r_+m)/m\to2\pi r_+$ as $m\to0$,
the function $f$ is regular throughout the bound-state
range. Applying the Euler--Maclaurin formula and using
$r_+=r_0+\mathcal O(\epsilon)$, we obtain
\begin{equation}
\label{eq:SchwarzianKKAsymptotics}
    \log Z_{\rm b.s.}^{(l\neq0)}
    =
    -\frac1\epsilon\int_0^1dm\,f(m;r_0)
    +\mathcal O(1)~.
\end{equation}

For the continuum contribution, the scattering zeros
\eqref{eq:SchwarzianZeroContribution} reproduce the
right-moving factor, which is temperature independent
at fixed $T_R$. Evaluating the angular products associated
with the continuum shadows and the uncrossed Schwarzian
poles in \eqref{eq:SchwarzianPoleHelicityFactors}, we obtain
\begin{equation}
\label{eq:SchwarzianUContinuumAngularProduct}
    \log Z_{\rm cont}^{(u)}
    =
    \sum_{k=2}^{K}
    \log\left[2\sinh\big(\pi r_+(2-k\epsilon)\big)\right]
    -
    \sum_{k=K+1}^{\infty}
    \log\left[2\sinh(\pi r_+k\epsilon)\right]~.
\end{equation}
Using \eqref{eq:AngularProductLogDecomposition}, the linear
terms combine into
$\pi r_+[2(K-1)-\epsilon(\zeta(-1)-1)]$, where we have
used the regularized sum
$\sum_{k=2}^{\infty}k=\zeta(-1)-1$.
Since $g$ is regular throughout the integration ranges
of the shadows and the uncrossed poles, we can apply
the Euler--Maclaurin formula directly. Their respective
integrals extend over $1\leq m\leq2$ and
$1\leq m<\infty$, and therefore cancel over the interval
$1\leq m\leq2$. We thus obtain
\begin{equation}
\label{eq:BTZContinuumAsymptotics}
    \log Z_{\rm cont}
    =
    \pi r_+\left[2(K-1)-\epsilon\big(\zeta(-1)-1\big)\right]
    -\frac1\epsilon\int_2^\infty dm\,g(m;r_0)
    +\mathcal O(1)~.
\end{equation}
Here, the right-moving contribution has been absorbed
into the terms of order unity. Since
$K=\epsilon^{-1}+\mathcal O(1)$, neither the
non-axisymmetric bound states nor the continuous spectrum
generates a logarithmic correction.\footnote{
At temperatures corresponding precisely to a Levinson
transition, we use the crossing prescription established
in Section~\ref{sec:LevinsonOneLoop}. Since the regularized
angular products remain finite at $m=1$, this affects
only the contribution of the Matsubara sector at the
crossing by terms of order unity, without modifying the
logarithmic coefficient.
}

Finally, to combine the axisymmetric and non-axisymmetric
bound-state contributions, we notice from
\eqref{eq:AngularProductLogDecomposition} and
\eqref{eq:SchwarzianKKDeterminantFunction} that
\begin{equation*}
    f(m;r_+)+\log[m(2-m)]
    =
    2\pi r_++g(m;r_+)+g(2-m;r_+)~.
\end{equation*}
Combining the axisymmetric asymptotics
\eqref{eq:SchwarzianBoundStateAsymptotics} with
\eqref{eq:SchwarzianKKAsymptotics}, we obtain
\begin{equation}
\label{eq:SchwarzianDiscreteSpectrumAsymptotics}
    \log Z_{\rm b.s.}
    =
    -2\pi r_+(K-1)
    -\frac1\epsilon\int_0^2dm\,g(m;r_0)
    +\frac32\log\epsilon+\mathcal O(1)~.
\end{equation}
\bibliographystyle{JHEP}
\bibliography{biblio}

\end{document}